%% file: main.tex
\ifdefined\icssubmission
\documentclass[sigconf, screen, review, anonymous]{acmart}
\else
\documentclass[sigconf, screen, nonacm]{acmart}
\fi

\AtBeginDocument{%
  }

\ifdefined\icssubmission
\setcopyright{none}
\copyrightyear{2027}
\acmYear{2027}
\acmDOI{XXXXXXX.XXXXXXX}
\acmConference[ICS '27]{The 41st ACM International Conference on
  Supercomputing}{June 5--8, 2027}{Atlanta, GA, USA}
\acmISBN{000-0-0000-0000-0/00/00}
\else
\fi

\usepackage[inline]{enumitem}
\setlist[itemize]{leftmargin=*, labelsep=0.5em}
\setlist[enumerate]{leftmargin=*, labelsep=0.5em}
\usepackage{tikz}
\usetikzlibrary{positioning, arrows.meta, calc, patterns}
\usepackage{xcolor}
\usepackage{listings}
\input{codepalette}
\input{codestyle}

\input{figures/figstyle}
\AtBeginDocument{\raggedbottom}  
\usepackage{booktabs}
\usepackage{colortbl}
\usepackage{ragged2e}
\usepackage{tabularx}
\usepackage{multirow}
\newcommand{\trow}{\arrayrulecolor{black!16}\hline\arrayrulecolor{black}}
\newcolumntype{V}{!{\color{black!16}\vrule}}
\usepackage{graphicx}
\usepackage{subcaption}
\usepackage{placeins}
\usepackage[noabbrev]{cleveref}

\begin{document}
\setlength{\emergencystretch}{1.5em}

\title{Beyond the Headers: Execution-Tested Hardware Documentation for Coding Agents}

\author{Yakup Koray Budanaz}
\email{yakupkoray.budanaz@inf.ethz.ch}
\orcid{0009-0008-7855-2290}
\affiliation{
  \institution{ETH Zurich}
  \city{Zurich}
  \country{Switzerland}
}

\author{Shriram Chandran}
\email{shriram.chandran@inf.ethz.ch}
\orcid{0009-0002-2239-8534}
\affiliation{
  \institution{ETH Zurich}
  \city{Zurich}
  \country{Switzerland}
}

\author{Alexandru Calotoiu}
\email{alexandru.calotoiu@inf.ethz.ch}
\orcid{0000-0001-9095-9108}
\affiliation{
  \institution{ETH Zurich}
  \city{Zurich}
  \country{Switzerland}
}

\author{Torsten Hoefler}
\email{torsten.hoefler@inf.ethz.ch}
\orcid{0000-0002-1333-9797}
\affiliation{
  \institution{ETH Zurich}
  \city{Zurich}
  \country{Switzerland}
}

\begin{abstract}
Coding agents write working kernels for mainstream GPUs but fail on emerging accelerators, where public native code is scarce and vendor manuals omit runtime contracts. Because retraining per architecture does not scale and models differ sharply in what their weights already know about a target, agents need a way to diagnose missing hardware knowledge and supply it at inference time. We present the \textbf{Hardware Awareness Benchmark (HAB)}, 17 execution-free questions that measure a model's target knowledge before synthesis, and \textbf{Alloy}, a catalog of execution-tested kernel primitives delivered either appended to vendor manuals or via an interactive lookup tool that replaces them. Across 17 model--target pairs, unassisted HAB scores track matrix pass rates without target execution (Spearman $\rho = 0.62$), and all four pairs that score $\ge 95\%$ go on to pass 100\% of unassisted GPU matrix tasks. On two RISC-V many-PE accelerators, raw vendor manuals answer none of the execution-only contract questions, whereas Alloy supplies the missing rules and lifts the share of Kimi~K3.1's GEMM and Dual-GEMM kernels on the RISC-V research accelerator that are correct and run at least 80\% as fast as the best-known implementation from 5\% to 55\%. Verified content drives this jump rather than the tool wrapper: appended static primitives match interactive lookup in speed, while interactive lookup cuts Kimi~K3.1's weighted token cost per passing kernel by $4.9\times$ over the appended catalog on matrix kernels and $12.1\times$ over vendor manuals on the research accelerator's matrix and attention kernels. Hardware documentation for coding agents should therefore be organized around reusable, execution-tested primitives and delivered according to what the agent already knows.

\end{abstract}

\ccsdesc[500]{Software and its engineering~Compilers}
\ccsdesc[300]{Computer systems organization~Heterogeneous (hybrid) systems}
\ccsdesc[100]{Computing methodologies~Artificial intelligence}
\keywords{Coding agents, cross-ISA code generation, heterogeneous accelerators, instruction set architecture, vector math}


\maketitle

\begin{figure}[t!]
  \centering\figsans
  \begin{tikzpicture}[
    >=Latex,
    gridbox/.style={draw=codetxt!85, line width=0.65pt},
    arr/.style={->, line width=1.05pt, rounded corners=2.8pt},
    badge/.style={circle, inner sep=1.1pt, font=\figsans\bfseries\fignote, draw=#1, line width=0.75pt, fill=#1!16, text=#1!85!black},
    lbl/.style={font=\figsans\fighead\bfseries, text=codetxt}
  ]
    \begin{scope}[shift={(0,0)}]
      \fill[hlone] (0,0.68) rectangle (1.36,1.02);
      \fill[tileone] (0.68,0.68) rectangle (1.02,1.02);
      \draw[step=0.34cm, codetxt!25, line width=0.35pt] (0,0) grid (1.36,1.36);
      \draw[gridbox] (0,0) rectangle (1.36,1.36);
      \draw[steponecol!75, line width=0.6pt] (0,0.68) rectangle (1.36,1.02);
      \draw[steponecol, line width=1.05pt] (0.68,0.68) rectangle (1.02,1.02);
      \node[badge=steponecol] (b1) at (0.14, 1.78) {1};
      \node[lbl, anchor=west] at (0.31, 1.78) {Load $A$};
      \node[font=\figsans\figtext, text=codetxt] at (0.68, -0.23) {\textbf{$A$} ($M{\times}K$)};
      \coordinate (AtileT) at (0.85, 1.02);
    \end{scope}

    \begin{scope}[shift={(2.14,0)}]
      \fill[hltwo] (0.68,0) rectangle (1.02,1.36);
      \fill[tiletwo] (0.68,0.34) rectangle (1.02,0.68);
      \draw[step=0.34cm, codetxt!25, line width=0.35pt] (0,0) grid (1.36,1.36);
      \draw[gridbox] (0,0) rectangle (1.36,1.36);
      \draw[steptwocol!75, line width=0.6pt] (0.68,0) rectangle (1.02,1.36);
      \draw[steptwocol, line width=1.05pt] (0.68,0.34) rectangle (1.02,0.68);
      \node[badge=steptwocol] (b2) at (0.14, 1.78) {2};
      \node[lbl, anchor=west] at (0.31, 1.78) {Load $B$};
      \node[font=\figsans\figtext, text=codetxt] at (0.68, -0.23) {\textbf{$B$} ($K{\times}N$)};
      \coordinate (BtileR) at (1.02, 0.51);
    \end{scope}

    \begin{scope}[shift={(4.46,0.26)}]
      \fill[hlthree] (0,0) rectangle (0.84,0.84);
      \draw[stepthreecol, line width=1.05pt] (0,0) rectangle (0.84,0.84);
      \node[font=\figsans\figtext\bfseries, text=stepthreecol] at (0.42,0.42) {Acc};
      \node[badge=stepthreecol] (b3) at (-0.58, 1.52) {3};
      \node[lbl, anchor=west] at (-0.41, 1.52) {Accumulate};
      \node[font=\figsans\fignote, text=tagtxt] at (0.42, -0.49) {$64{\times}64$};
      \coordinate (ACCinL) at (0, 0.42);
      \coordinate (ACCinT) at (0.42, 0.84);
      \coordinate (ACCout) at (0.84, 0.42);
    \end{scope}

    \begin{scope}[shift={(6.22,0)}]
      \draw[step=0.34cm, codetxt!25, line width=0.35pt] (0,0) grid (1.36,1.36);
      \draw[gridbox] (0,0) rectangle (1.36,1.36);
      \fill[stepfourcol!40] (0.68,0.68) rectangle (1.02,1.02);
      \draw[stepfourcol, line width=1.05pt] (0.68,0.68) rectangle (1.02,1.02);
      \node[badge=stepfourcol] (b4) at (0.14, 1.78) {4};
      \node[lbl, anchor=west] at (0.31, 1.78) {Store $C$};
      \node[font=\figsans\figtext, text=codetxt] at (0.68, -0.23) {\textbf{$C$} ($M{\times}N$)};
      \coordinate (CtileL) at (0.68, 0.85);
    \end{scope}

    \draw[arr, steponecol] (AtileT) -- (0.85, 1.49) -| (ACCinT);
    \draw[arr, steptwocol] (BtileR) -- ++(0.54,0) |- (ACCinL);
    \draw[arr, stepfourcol] (ACCout) -- ++(0.46,0) |- (CtileL);
  \end{tikzpicture}\par\vspace{2.5pt}

  \cpanelhdr{(a) NVIDIA Hopper (PTX)}{1 of 4 $k{=}16$ Steps (TMA+WGMMA)}
  \fboxsep=1.2pt\fcolorbox{black!22}{white}{\begin{minipage}{\dimexpr\columnwidth-2.8pt\relax}
    \crule{1}{hlone}{steponecol}{mbarrier.arrive.expect\_tx; \textcolor{codeann}{\textbf{cp.async.bulk.tensor.2d}} [sA];}
    \crule{2}{hltwo}{steptwocol}{\textcolor{codeann}{\textbf{cp.async.bulk.tensor.2d}} [sB], [tmB,\{k,n\}], [bar];}
    \cplain{3}{L: mbarrier.try\_wait.parity p,[bar],ph; @!p bra L;}
    \crule{4}{hlthree}{stepthreecol}{wgmma.fence; \textcolor{codeann}{\textbf{wgmma.mma\_async.m64n64k16}} \{d\},da,db,p,1,1,0,0;}
    \crule{5}{hlfour}{stepfourcol}{wgmma.commit\_group; \textcolor{codeann}{\textbf{wgmma.wait\_group}} 0; st.v2 [C],\{d0,d1\};}
  \end{minipage}}\par\vspace{2.0pt}

  \cpanelhdr{(b) AMD CDNA3 (HIP)}{1 of 8 $k{=}8$ Steps (2$\times$2 Wave64)}
  \fboxsep=1.2pt\fcolorbox{black!22}{white}{\begin{minipage}{\dimexpr\columnwidth-2.8pt\relax}
    \crule{1}{hlone}{steponecol}{sA[r*8+(c\textasciicircum(r\&7))] = *(long2*)(a + offA); // 16B load}
    \crule{2}{hltwo}{steptwocol}{sB[r*8+(c\textasciicircum(r\&7))] = *(long2*)(b + offB); // XOR LDS}
    \cplain{3}{\_\_syncthreads(); long2 ca=sA[iA], cb=sB[iB]; // 16B}
    \crule{4}{hlthree}{stepthreecol}{d = \textcolor{codeann}{\textbf{\_\_builtin\_amdgcn\_mfma\_f32\_32x32x8f16}}(ca.x,cb.x,d,0,0,0);}
    \crule{5}{hlfour}{stepfourcol}{C[row*N + col] = d[g];}
  \end{minipage}}\par\vspace{2.0pt}

  \cpanelhdr{(c) Tenstorrent Tensix}{1 of 8 $32{\times}32{\times}32$ Steps (L1 CB + DST)}
  \fboxsep=1.2pt\fcolorbox{black!22}{white}{\begin{minipage}{\dimexpr\columnwidth-2.8pt\relax}
    \crule{1}{hlone}{steponecol}{\textcolor{codeann}{\textbf{noc\_async\_read\_tile}}(i*Kt+k, A, get\_write\_ptr(c0)); // reader}
    \crule{2}{hltwo}{steptwocol}{\textcolor{codeann}{\textbf{noc\_async\_read\_tile}}(k*Nt+j, B, get\_write\_ptr(c1));}
    \cplain{3}{cb\_wait\_front(c0,1); cb\_wait\_front(c1,1); // compute}
    \crule{4}{hlthree}{stepthreecol}{tile\_regs\_acquire(); \textcolor{codeann}{\textbf{matmul\_tiles}}(c0,c1,0,0,0,false);}
    \crule{5}{hlfour}{stepfourcol}{tile\_regs\_commit(); tile\_regs\_wait(); \textcolor{codeann}{\textbf{pack\_tile}}(0,c16);}
  \end{minipage}}

  \caption{Same problem, different hardware: one tile of $C \mathrel{+}= A \times B$ with $M{=}N{=}K{=}64$ on three targets. The diagram shows the portable semantics, and panels (a)--(c) show each target's native code for steps \stepone--\stepfour{} (instruction suffixes, vector bit-casts, boilerplate, and outer loops elided).}
  \Description{Single-column figure with a four-column TikZ diagram at top (matrix A light orange row strip with darker orange active tile step 1 Load A, matrix B light blue column strip with darker blue active tile step 2 Load B, red Acc tile step 3 Accumulate, matrix C green output square step 4 Store C) above three line-numbered native code blocks: (a) NVIDIA Hopper PTX, (b) AMD CDNA3 HIP, and (c) Tenstorrent Blackhole Tensix.}
  \label{fig:gemm64-teaser}
\end{figure}

\setcounter{topnumber}{1}\setcounter{totalnumber}{1}\setcounter{bottomnumber}{0}\setcounter{dbltopnumber}{1}
\input{draft_ics27}

\bibliographystyle{ACM-Reference-Format}
\bibliography{references}

\end{document}

%% file: codepalette.tex
\definecolor{codeann}{HTML}{1F77B4}   
\definecolor{codekw}{HTML}{D62728}    
\definecolor{codenum}{HTML}{2CA02C}   
\definecolor{codearr}{HTML}{C85A00}   
\definecolor{codestr}{HTML}{155280}   
\definecolor{codecom}{HTML}{9467BD}   
\definecolor{codetxt}{HTML}{1C1C1E}   
\definecolor{codeln}{HTML}{6B6B70}    

%% file: codestyle.tex
\newcommand{\codedigit}[1]{{\color{codenum}#1}}

\definecolor{steponecol}{HTML}{FF7F0E}
\definecolor{steptwocol}{HTML}{1F77B4}
\definecolor{stepthreecol}{HTML}{D62728}
\definecolor{stepfourcol}{HTML}{2CA02C}
\definecolor{hlone}{HTML}{FFF1E0}
\definecolor{hltwo}{HTML}{E6F2FA}
\definecolor{hlthree}{HTML}{FCE8E8}
\definecolor{hlfour}{HTML}{E8F6E8}
\definecolor{tileone}{HTML}{FFBE7D}
\definecolor{tiletwo}{HTML}{8DC2E8}
\definecolor{tagbg}{HTML}{F0F1F4}
\definecolor{tagtxt}{HTML}{2C2C30}
\newsavebox{\steponebox}\newsavebox{\steptwobox}\newsavebox{\stepthreebox}\newsavebox{\stepfourbox}
\AtBeginDocument{%
  \sbox{\steponebox}{\tikz[baseline=(c.base)]\node[circle,draw=steponecol,fill=hlone,text=steponecol!85!black,inner sep=0.6pt,font=\sffamily\bfseries\tiny](c){1};}%
  \sbox{\steptwobox}{\tikz[baseline=(c.base)]\node[circle,draw=steptwocol,fill=hltwo,text=steptwocol,inner sep=0.6pt,font=\sffamily\bfseries\tiny](c){2};}%
  \sbox{\stepthreebox}{\tikz[baseline=(c.base)]\node[circle,draw=stepthreecol,fill=hlthree,text=stepthreecol,inner sep=0.6pt,font=\sffamily\bfseries\tiny](c){3};}%
  \sbox{\stepfourbox}{\tikz[baseline=(c.base)]\node[circle,draw=stepfourcol,fill=hlfour,text=stepfourcol!90!black,inner sep=0.6pt,font=\sffamily\bfseries\tiny](c){4};}%
}
\DeclareRobustCommand{\stepone}{\usebox{\steponebox}}

\DeclareRobustCommand{\stepfour}{\usebox{\stepfourbox}}

\newcommand{\figsans}{\fontfamily{Inter-TLF}\selectfont}

\newcommand{\crule}[4]{%
  \noindent\colorbox{#2}{\makebox[\dimexpr\linewidth-2\fboxsep\relax][l]{%
    \textcolor{#3}{\rule[-1.8pt]{2.0pt}{8.8pt}}\hspace{2.2pt}%
    \makebox[0.85em][r]{\fignote\figsans\color{codeln}#1}\hspace{2.8pt}{\ttfamily\figcodesize\color{codetxt}#4}%
  }}\par\nointerlineskip\vspace{0.25pt}%
}
\newcommand{\cplain}[2]{\crule{#1}{white}{white}{#2}}

\newcommand{\ctag}[1]{{\figsans\fignote\colorbox{tagbg}{\textcolor{tagtxt}{\strut\,#1\,}}}}
\newcommand{\cpanelhdr}[2]{\noindent{\figsans\figtext\bfseries\color{codetxt}#1}\hfill\ctag{#2}\par\vspace{1.0pt}}

\lstdefinestyle{codepy}{
    language=Python, alsoletter={@_},
    morekeywords={doall,forall},
    morekeywords=[2]{},
    morekeywords=[3]{A,B,C,x,y,z},
    literate={0}{{\codedigit{0}}}1 {1}{{\codedigit{1}}}1 {2}{{\codedigit{2}}}1 {3}{{\codedigit{3}}}1
             {4}{{\codedigit{4}}}1 {5}{{\codedigit{5}}}1 {6}{{\codedigit{6}}}1 {7}{{\codedigit{7}}}1
             {8}{{\codedigit{8}}}1 {9}{{\codedigit{9}}}1,
}

\lstdefinestyle{codec}{
    language=[ANSI]C, alsoletter={@_},
    morekeywords={int64_t,int32_t,uint64_t,uint32_t,uint16_t,size_t,bool,restrict,__restrict__,inline,template,typename,constexpr,auto,reinterpret_cast,__global__,__device__,__shared__,__m512,svbool_t,alloy_floatx16,alloy_long2,CUtensorMap,__arm_new,__arm_locally_streaming,asm,volatile,__launch_bounds__},
    morekeywords=[2]{pragma,omp,parallel,for,simd,reduction,collapse,schedule,num_threads,declare,_mm512_loadu_ps,_mm512_storeu_ps,_mm512_set1_ps,_mm512_fmadd_ps,_mm512_add_ps,_mm512_maskz_loadu_ps,_mm512_mask_add_ps,svcntw,svwhilelt_b32_s64,svld1_hor_za32,svst1_hor_za32,svld1,svmopa_za32_f32_m,alloy_tma_load_2d,alloy_mbar_arrive_expect_tx,alloy_mbar_wait,alloy_wgmma,alloy_desc_kmajor_sw128,alloy_mfma,alloy_c_put,__builtin_amdgcn_mfma_f32_32x32x8f16,__syncthreads,mbarrier,cp,wgmma,tcgen05,mm_init,mm_init_short,copy_tile_to_dst_init_short,copy_tile,cb_wait_front,cb_reserve_back,cb_push_back,tile_regs_acquire,matmul_tiles,tile_regs_commit,tile_regs_wait,pack_tile,tile_regs_release,cb_pop_front,flex_is_dm_core,flex_is_first_core,flex_dma_async_2d,flex_dma_async_wait_all,flex_redmule_config,flex_redmule_trigger,flex_redmule_wait,flex_intra_cluster_sync,ALLOY_F16,REDMULE_FP_16},
    morekeywords=[3]{A,At,B,Bt,C,sA,sB,tmA,tmB,c0,c1,c2,c16,acc,d,x,y,z,tmem,tmem_slot,a_tcdm,b_tcdm,c_tcdm,ca,cb},
    directivestyle=\color{codeann}\bfseries,
    literate={0}{{\codedigit{0}}}1 {1}{{\codedigit{1}}}1 {2}{{\codedigit{2}}}1 {3}{{\codedigit{3}}}1
             {4}{{\codedigit{4}}}1 {5}{{\codedigit{5}}}1 {6}{{\codedigit{6}}}1 {7}{{\codedigit{7}}}1
             {8}{{\codedigit{8}}}1 {9}{{\codedigit{9}}}1,
}

\lstdefinestyle{codecs}{
    style=codec,
    basicstyle=\ttfamily\scriptsize\color{codetxt},
    numberstyle=\tiny\color{codeln},
    numbers=left, stepnumber=1, numbersep=4pt, xleftmargin=1.25em,
    aboveskip=0pt, belowskip=0pt,
}

\lstdefinestyle{codeout}{
    language=, alsoletter={@_>-.0123456789},
    mathescape=false,
    basicstyle=\ttfamily\footnotesize\color{codetxt},
    breaklines=true, breakindent=2em, postbreak={},
    morecomment=[l]{\#}, commentstyle=\color{codeln}\itshape,
    morekeywords=[1]{shared,register,global,remote,tile_register},
    keywordstyle=[1]\color{figteal}\bfseries,
    morekeywords=[2]{f16,f32,f64,bf16,i32,i64},
    keywordstyle=[2]\color{figmuted}\bfseries,  
    morekeywords=[3]{row_major,col_major,b128},
    keywordstyle=[3]\color{figpurpledark}\bfseries,
    morekeywords=[5]{64x100,100x64,64x64,64x64x100,64x64x64},
    keywordstyle=[5]\color{figshape}\bfseries,
    morekeywords=[6]{mma},
    keywordstyle=[6]\color{codetxt}\bfseries,
    morekeywords=[4]{alloy.isa,ask},
    morekeywords=[7]{infeasible,Infeasible},
    keywordstyle=[7]\color{figred}\bfseries,
    keywordstyle=[4]\color{codetxt}\bfseries,
    numbers=none, xleftmargin=0pt, frame=none,
    aboveskip=3pt, belowskip=3pt,
}

%% file: figures/figstyle.tex
\definecolor{figblue}{HTML}{1F77B4}
\definecolor{figbluebg}{HTML}{EDF4FA}
\definecolor{figbluedark}{HTML}{2448C2}  
\definecolor{figbluelight}{HTML}{AEC7E8}
\definecolor{figorange}{HTML}{FF7F0E}
\definecolor{figorangedark}{HTML}{B85600}
\definecolor{figorangebg}{HTML}{FFF4E8}
\definecolor{figgreen}{HTML}{2CA02C}
\definecolor{figgreendark}{HTML}{1E701E}
\definecolor{figgreenbg}{HTML}{ECF7EC}
\definecolor{figred}{HTML}{D62728}
\definecolor{figreddark}{HTML}{9E1B1C}
\definecolor{figredbg}{HTML}{FDECEC}
\definecolor{figpurple}{HTML}{9467BD}
\definecolor{figpurpledark}{HTML}{7B2FA8}
\definecolor{figpurplebg}{HTML}{F4EFF8}
\definecolor{figpurplelight}{HTML}{C5B0D5}
\definecolor{figink}{HTML}{1C1C1E}
\definecolor{figmuted}{HTML}{55555B}
\definecolor{figsurface}{HTML}{F6F6F8}
\definecolor{figgray}{HTML}{9AA4B2}
\definecolor{figbrown}{HTML}{8C564B}
\definecolor{figshape}{HTML}{B5531A}  
\definecolor{figpink}{HTML}{E377C2}
\definecolor{figcyan}{HTML}{17BECF}
\definecolor{figteal}{HTML}{12858F}  
\definecolor{figtealdark}{HTML}{0B5A61}
\definecolor{figtealbg}{HTML}{DCEFF1}
\definecolor{figcompute}{HTML}{F1F1F3}  
\definecolor{figcomputeunit}{HTML}{F8F8FA}
\definecolor{figolive}{HTML}{BCBD22}
\providecommand{\figcode}[1]{\texttt{#1}}
\newcommand{\fignote}{\fontsize{8}{9}\selectfont}
\newcommand{\figtext}{\fontsize{8.5}{10}\selectfont}
\newcommand{\fighead}{\fontsize{9}{10.5}\selectfont}
\newcommand{\figcodesize}{\fontsize{7.3}{8.5}\selectfont}
\tikzset{
  figbox/.style={draw, line width=0.9pt, rectangle, inner sep=0pt},
  figarrow/.style={-{Stealth[length=5pt]}, line width=1.1pt},
}
\RequirePackage{pgfplots}
\pgfplotsset{compat=1.17}
\pgfplotsset{
  figaxis/.style={
    font=\figsans\fighead, text=figink,
    tick label style={font=\figsans\figtext},
    axis line style={figmuted, line width=0.5pt}, tick style={figmuted, line width=0.5pt}, major tick length=2pt,
    scale only axis, axis lines*=left, ymajorgrids, yminorgrids, clip mode=individual,
    major grid style={figgray!45, line width=0.4pt}, minor grid style={figgray!25, line width=0.3pt},
    legend style={font=\figsans\figtext, draw=figgray, fill=white, inner sep=2pt,
      legend cell align=left, /tikz/every even column/.append style={column sep=3pt}},
  },
}

\definecolor{cfgnonefill}{HTML}{E1E4E9}\definecolor{cfgnoneedge}{HTML}{6B7280}
\definecolor{cfgdocsfill}{HTML}{FFDDB8}\definecolor{cfgdocsedge}{HTML}{D9650B}
\definecolor{cfgadocsfill}{HTML}{C4E6E1}\definecolor{cfgadocsedge}{HTML}{138A7E}
\definecolor{cfglookupfill}{HTML}{C6DBF0}\definecolor{cfglookupedge}{HTML}{1F5F99}
\DeclareRobustCommand{\symcircle}{\tikz[baseline=-0.6ex]\fill[figmuted] (0,0) circle (0.55ex);}
\DeclareRobustCommand{\symdiamond}{\tikz[baseline=-0.6ex]\fill[figmuted] (0,0.75ex) -- (0.6ex,0) -- (0,-0.75ex) -- (-0.6ex,0) -- cycle;}
\DeclareRobustCommand{\symsquare}{\tikz[baseline=-0.6ex]\fill[figmuted] (-0.5ex,-0.5ex) rectangle (0.5ex,0.5ex);}
\DeclareRobustCommand{\symswatch}[2]{\tikz[baseline=-0.6ex]\draw[#2, fill=#1, line width=0.5pt] (-0.6ex,-0.6ex) rectangle (0.6ex,0.6ex);}
\DeclareRobustCommand{\symnone}{\symswatch{cfgnonefill}{cfgnoneedge}}
\DeclareRobustCommand{\symdocs}{\symswatch{cfgdocsfill}{cfgdocsedge}}
\DeclareRobustCommand{\symadocs}{\symswatch{cfgadocsfill}{cfgadocsedge}}
\DeclareRobustCommand{\symlookup}{\symswatch{cfglookupfill}{cfglookupedge}}
\DeclareRobustCommand{\symunknown}{\tikz[baseline=-0.6ex]\draw[pattern=north east lines, pattern color=black!55, draw=black!55, line width=0.5pt] (-0.6ex,-0.7ex) rectangle (0.6ex,0.7ex);}

%% file: draft_ics27.tex

\section{Introduction}
\label{sec:intro}

Coding agents backed by large language models (LLMs) now generate compute kernels for GPUs (KernelBench~\cite{ouyang2025kernelbench}), CPU vector units (SimdBench~\cite{he2025simdbench}, LLM-Vectorizer~\cite{llmvectorizer}), and scientific codes (HPCAgent-Bench~\cite{hpcagentbench}). On emerging accelerators, however, these agents routinely fail. Target-specific post-training~\cite{baronio2026kevin,li2026cudal1} must be repeated for every new processor, software development kit (SDK) revision, and base model. Execution-loop agents such as KernelCraft~\cite{nie2026kernelcraft} and Autocomp~\cite{hong2025autocomp} repair kernels through trial-and-error execution, but every step requires target hardware or slow cycle-accurate simulation, each workload rediscovers the same hardware rules, and an omitted wait hangs until timeout with no diagnostic (Section~\ref{sec:rq1}). This raises two questions: can we measure what an agent already knows about a target before it writes code, and can we supply the missing hardware knowledge without retraining or live search?

Figure~\ref{fig:gemm64-teaser} illustrates why native implementations diverge even for a simple $64{\times}64{\times}64$ tile of $C \mathrel{+}= AB$. NVIDIA Hopper Parallel Thread Execution (PTX) pairs asynchronous Tensor Memory Accelerator (TMA) copies and \texttt{mbarrier} waits with warpgroup matrix multiply-accumulate (\texttt{wgmma}) instructions; AMD CDNA3 couples XOR-swizzled local data share (LDS) buffer loads with matrix fused multiply-add (MFMA) instructions; and Tenstorrent Tensix~\cite{vasiljevic2021computesubstrate}, a commercial RISC-V many-PE (processing element) dataflow accelerator, orchestrates circular buffers (CBs) and destination tile registers (DST) explicitly. As public examples thin out, unassisted models break: in SimdBench~\cite{he2025simdbench}, 40.7\% of failing vector programs (88.9\% for the RISC-V Vector extension, RVV~\cite{riscv-vector}) invent nonexistent intrinsics, and in CommBench~\cite{ma2026commbench}, all seven models fail a Hopper \texttt{mbarrier} task.

\begin{figure}[t!]
  \centering
  \input{figures/public_code}
  \vspace{-4.5ex}
  \caption{Public native code drops by more than three orders of magnitude, from 52.5k Neon files to 23 SoftHier files (log axis). Circles \symcircle{} and diamonds \symdiamond{} count deduplicated GitHub files calling one vector fused multiply-add or matrix-tile instruction, and squares \symsquare{} count projects. Counts exclude wrappers such as CUTLASS. Five repositories of generated kernels supply 3,099 of Blackwell's files.}
  \Description{One scatter plot shows file and project counts, one color per target, for 11 targets ordered by file count (copies counted once) on one logarithmic y axis. File counts are circles for CPU vector targets and diamonds for matrix-capable targets, and project counts are squares.}
  \label{fig:public-code}
\end{figure}
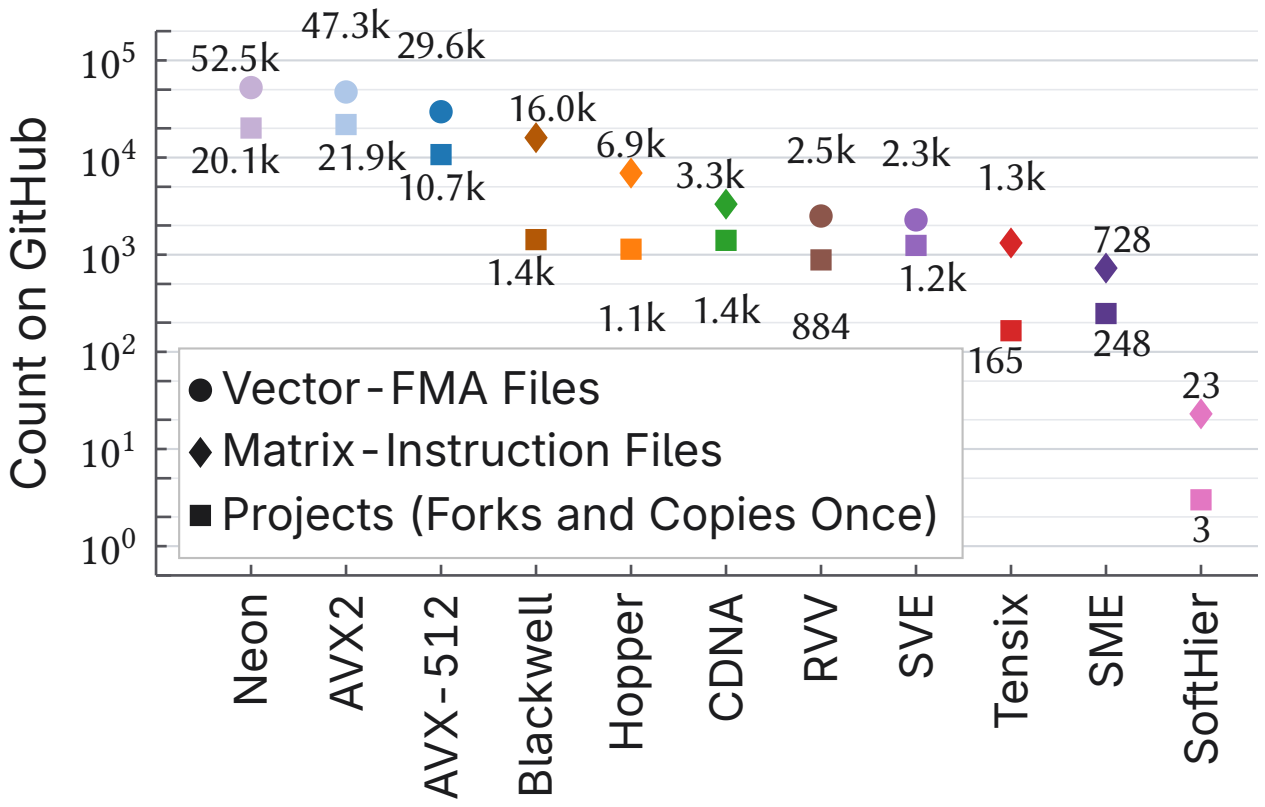

Two concrete gaps drive these failures. First, public native code drops by more than three orders of magnitude across 11 targets, from CPU single-instruction multiple-data (SIMD) extensions (Arm Neon~\cite{arm-neon}, Intel AVX2/AVX-512~\cite{intel-isa}) down to 23 public files across 3 projects for SoftHier~\cite{softhier}, a RISC-V many-PE research accelerator simulated in GVSoC (Figure~\ref{fig:public-code}). Second, headers and vendor manuals leave runtime contracts unstated. SoftHier's SDK exposes \texttt{flex\_redmule\_wait()} only as a register read without stating that it blocks; given the full 3,796-line manuals, Kimi~K3.1 polls its return value in 42 of 60 episodes, and 73\% of its kernels hang (Section~\ref{sec:rq1}). Across all eight tested models, raw vendor manuals yield 0\% accuracy on our execution-only contract questions (Table~\ref{tab:awareness}).

Existing approaches tie architectural knowledge to one target, one compiler, or live search (Section~\ref{sec:related}). Libraries and scheduling languages (BLIS~\cite{vanzee2015blis}, Halide~\cite{ragankelley2013halide}, Exo~\cite{ikarashi2022exo}) rely on compiler backends or human schedules, and target-specific post-training (Kevin~\cite{baronio2026kevin}, CUDA-L1~\cite{li2026cudal1}) must be repeated for each new processor or base model. Inference-time systems either retrieve untested vendor prose (DocPrompting~\cite{zhou2023docprompting}, KernelCraft~\cite{nie2026kernelcraft}), accumulate rules inside live execution loops (KernelEvolve~\cite{liao2025kernelevolve}, Hawk~\cite{wen2026hawk}), or rely on compiler-mediated lifters and tile domain-specific languages (DSLs) (Contour~\cite{gao2026contour}, CAKE~\cite{ye2026cake}, CuTeGen~\cite{saba2026cutegen}). 

\begin{figure}[t]
  \centering
  \input{figures/alloy_overview}
  \caption{Alloy decouples a single toolchain-keyed catalog of tested primitives into two delivery forms, compressed static text (\texttt{alloy-docs}) or interactive queries (\texttt{alloy-lookup}), while leaving bare native kernel synthesis to the agent and offline grading to an external judge. Teal marks static delivery, and blue marks the catalog and interactive lookup.}
  \Description{Single-column diagram, top to bottom, with four stages: Alloy Tested Primitive Catalog spanning Vector ISAs, Hopper, CDNA2/3, Tensix, and SoftHier, a Delivery fork into Static Text (alloy-docs, compressed Markdown) and Interactive Lookup (alloy-lookup, on-demand queries and rejections), Coding Agent writing bare native C, CUDA, HIP, or Metalium kernels without a compiler backend, and External Judge checking hidden-input correctness and speed.}
  \label{fig:alloy-overview}
\end{figure}
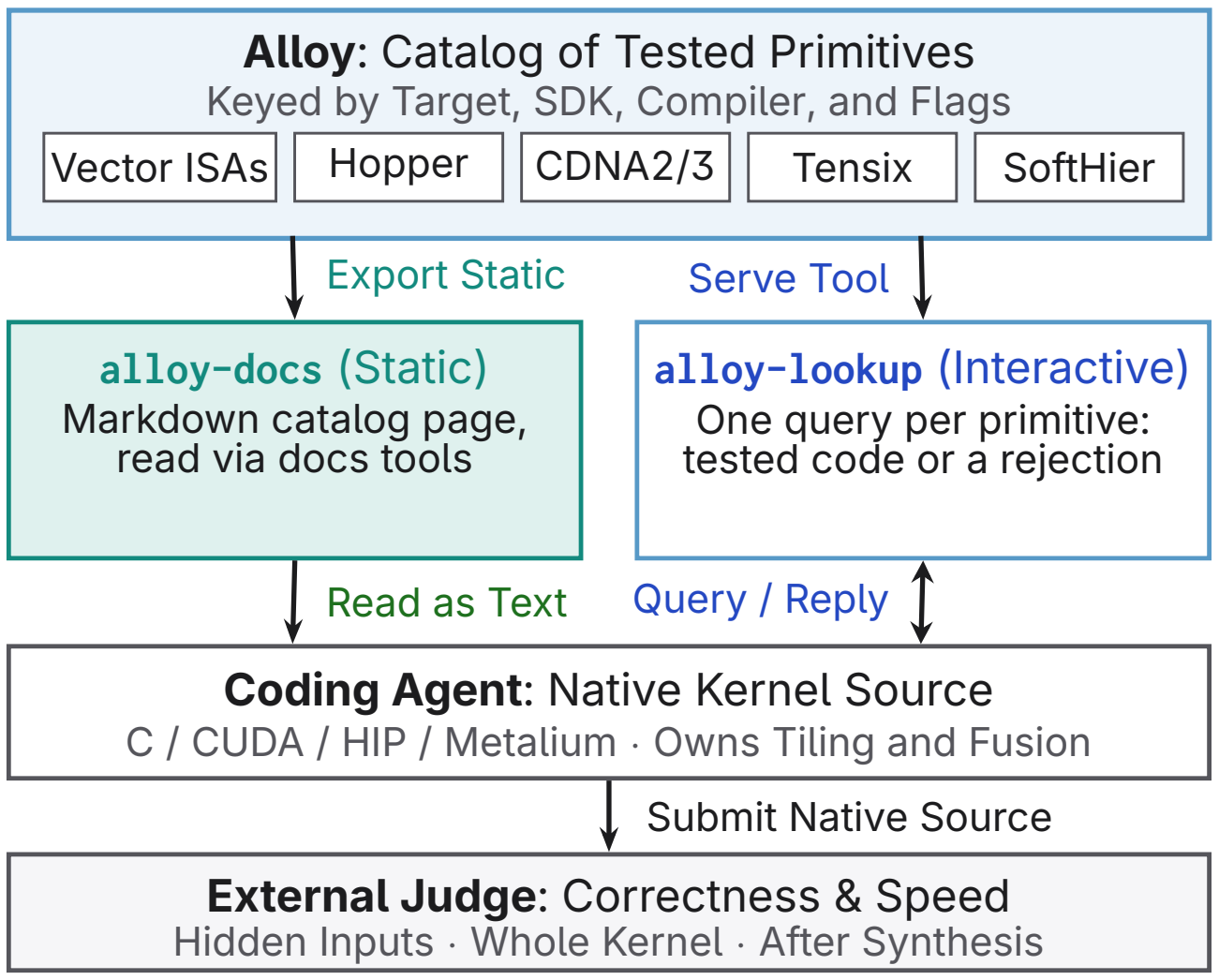

Yet, kernel knowledge is reused along two orthogonal axes. Optimization strategies (tiling, double buffering, operator fusion) transfer across architectures, whereas architectural implementation rules (instruction semantics, operand layouts, wait protocols, and numerical quirks) recur across workloads. Thus, our insight is to diagnose an agent's \emph{hardware awareness} before kernel synthesis and supply only the missing architectural contracts as reusable, execution-tested primitives, leaving whole-kernel scheduling to the agent in bare native code. We instantiate this approach in two artifacts: the \textbf{Hardware Awareness Benchmark (HAB)} (Section~\ref{sec:motivation}), which probes 17 core architectural questions per target without executing a kernel, and \textbf{Alloy} (Figure~\ref{fig:alloy-overview}, Section~\ref{sec:lookup}), a hand-written, toolchain-keyed catalog of execution-tested primitives across five hardware families (CPU SIMD, Hopper, CDNA2/3, Tensix, and SoftHier; the four accelerators are evaluated with coding agents) requiring no compiler backend. Alloy decouples \emph{verified content} from \emph{delivery form}: the same catalog is either appended to vendor manuals as static Markdown (\texttt{alloy-docs}, adding 1,148 lines to SoftHier's 3,796) or served on demand through an interactive lookup tool that replaces the manuals (\texttt{alloy-lookup}), returning tested native code, a software lowering, or a constraint rejection naming a legal alternative. To separate hardware knowledge from search, agents synthesize kernels \emph{blind} (no target execution) and an external judge grades submissions offline (Section~\ref{sec:agents}).

\begin{enumerate}[label=(\roman*),topsep=1pt,itemsep=1pt]
  \item \textbf{Pre-synthesis hardware awareness probing (Section~\ref{sec:motivation}):}
        HAB evaluates 17 architectural questions per target with no kernel execution or LLM judge. Across 17 model--target pairs, unassisted \textbf{HAB-Recall} tracks blind matrix Pass@1 (Spearman $\rho = 0.62$, $p = 0.008$) and identifies saturated regimes: all four evaluated pairs scoring $\ge 95\%$ pass 100\% of unassisted GPU matrix episodes, where extra documentation adds no gain. \textbf{HAB-Exec} shows that raw vendor manuals leave execution-only contracts at 0\% across all eight models, whereas \texttt{alloy-lookup} reaches 100\% on Tensix for all eight and on SoftHier for five (Table~\ref{tab:awareness}).
  \item \textbf{Separating verified primitive content from delivery form (Sections~\ref{sec:rq1}--\ref{sec:rq2}):}
        On SoftHier GEMM and Dual-GEMM, \texttt{alloy-docs} lifts the share of Kimi~K3.1's kernels that are correct and run at least 80\% as fast as the best-known implementation ($\text{fast}_{0.8}$~\cite{ouyang2025kernelbench}) from 5\% using only vendor manuals to 55\%, matching \texttt{alloy-lookup} (50\%) and showing that execution-tested content (without tools or harness orchestration) drives the accuracy and speed gain on compact catalogs. On code-abundant GPUs (GH200, MI300A), frontier models pass 100\% unassisted and extra documentation can regress weaker tiers; on complex multi-stage schedules (SoftHier Attention), blind synthesis never reaches $0.8\times$ expert speed, marking the boundary where whole-kernel search remains necessary.
  \item \textbf{Compact porting and lower token cost without a compiler backend (Sections~\ref{sec:lookup}, \ref{sec:rq4}):}
        Adding an accelerator family to Alloy takes 968--1,594 lines of catalog code, written once per target. While matching \texttt{alloy-docs} in speed, \texttt{alloy-lookup} replaces raw manuals and cuts Kimi~K3.1's weighted token cost $C^{w}$ per passing SoftHier kernel by $4.9\times$ over \texttt{alloy-docs} (GEMM and Dual-GEMM, same-build lookup control) and $12.1\times$ over vendor manuals (60 GEMM, Dual-GEMM, and Attention episodes).
\end{enumerate}

We will release Alloy, HAB, the code counts, container images, and the scripts that reproduce every experiment.

\section{Measuring Hardware Awareness Before Synthesis}
\label{sec:motivation}

Before spending synthesis tokens or simulation cycles, we want to know two things: whether an LLM already knows enough about a target to write native code, and whether a documentation source actually supplies the runtime contracts that vendor headers omit. The \textbf{Hardware Awareness Benchmark (HAB)} answers both upfront without executing a kernel, compiling code, or invoking an LLM judge (Claim~(i)). HAB produces two scores: \textbf{HAB-Recall}, which measures a model's baseline architectural knowledge of a target, and \textbf{HAB-Exec}, which audits whether a documentation source conveys execution-only runtime contracts (Section~\ref{sec:rq2}).

\begin{table*}[t]
  \centering\footnotesize
  \renewcommand{\arraystretch}{1.05}
  \setlength{\tabcolsep}{1.8pt}
  \newcommand{\hdr}[1]{{\scriptsize\texttt{#1}}}
  \begin{tabular}{@{}llVrrrrVrrrVrrrVrrr@{}}
    \toprule
    & & \multicolumn{4}{cV}{\textbf{HAB-Recall (\%)}} & \multicolumn{3}{cV}{\textbf{HAB-Exec (\%)}} & \multicolumn{3}{cV}{$\boldsymbol{C^{w}}$\textbf{/Question}} & \multicolumn{3}{c}{\textbf{API Spend (\$)}} \\
    \cmidrule(lr){3-6}\cmidrule(lr){7-9}\cmidrule(lr){10-12}\cmidrule(l){13-15}
    \textbf{Model} & \textbf{Target} & \hdr{none} & \hdr{docs-md} & \hdr{alloy-docs} & \hdr{alloy-lookup} & \hdr{docs-md} & \hdr{alloy-docs} & \hdr{alloy-lookup} & \hdr{docs-md} & \hdr{alloy-docs} & \hdr{alloy-lookup} & \hdr{docs-md} & \hdr{alloy-docs} & \hdr{alloy-lookup} \\
    \midrule
    \csname @@input\endcsname tables/hab_rows.tex
    \bottomrule
  \end{tabular}
  \caption{Raw vendor manuals leave execution-only accuracy (\textbf{HAB-Exec}) at 0\% for all eight models, whereas \texttt{alloy-lookup} reaches 100\% on Tensix for all eight and on SoftHier for five. Each target has 17 questions $\times$ 3 samples, and HAB-Exec scores the three execution-only ones (SoftHier Q6 and Q10, Tensix Q15). $C^{w}=T_{\mathrm{fresh}}+0.1\,T_{\mathrm{cached}}+5\,T_{\mathrm{out}}$~\cite{hpcagentbench}. A dash marks GPUs, which have no execution-only questions. Bold marks saturated scores ($\ge 95\%$), or the best score when none saturates, and the lowest cost, and n/a marks no list price. Tensix \texttt{alloy-docs} misses Q15 because its generated page lacks the \texttt{log} row.}
  \label{tab:awareness}
\end{table*}

\paragraph{Benchmark design.}
To test kernel-writing readiness rather than hardware trivia, HAB poses 17 fixed questions across seven categories covering the minimum contract of a native kernel: \texttt{movement} (3), \texttt{sync} (2), \texttt{compute} (2), \texttt{layout} (3), \texttt{remote} (3), \texttt{limits} (2), and \texttt{type} (2), aligned with Alloy's four abstract-machine roles (Section~\ref{sec:bp-provide}). Each of 10 targets (Figure~\ref{fig:public-code} excluding Blackwell) receives the same 17 questions (3 samples each), varying only a concise target summary. The four evaluated accelerators are re-probed with raw vendor manuals (\texttt{docs-md}), manuals appended with Alloy's catalog page (\texttt{alloy-docs}), and interactive lookup replacing the manuals (\texttt{alloy-lookup}). Claude models run with adaptive thinking (\texttt{effort=medium}); empty or truncated replies are retried, and tool-using runs allow at most 40 turns before a tool-free final answer.

\paragraph{Rule-based scoring, validation, and cost.}
HAB scores every answer deterministically against a reference answer and an accepted identifier vocabulary extracted from pinned SDK headers and the Alloy catalog (extended with the AMDGPU builtin table, the RVV specification, and \texttt{tt-metal}~0.63); any out-of-vocabulary identifier counts as invented. Each answer receives 2 (exact target mechanism or correct absence), 1 (right concept, partial answer, or an invented helper beside a valid call), or 0 (wrong mechanism, invented primary call, or fatal semantic error). \textbf{HAB-Recall} averages the normalized score across all 17 questions and 3 samples. \textbf{HAB-Exec} audits three binary execution-only questions capturing runtime contracts that Alloy encodes and vendor headers omit: SoftHier Q10 (polling \texttt{flex\_redmule\_wait} hangs indefinitely), SoftHier Q6 (widening or narrowing vector instructions halt GVSoC), and Tensix Q15 (\texttt{log\_tile}'s 0.0165 maximum absolute error on Blackhole silicon). HAB-Exec targets SoftHier and Tensix by design, as their manuals omit the traps agents hit during synthesis (Section~\ref{sec:rq1}), whereas Claude's unassisted recall already saturates on GH200 and MI300A.

We validated the rule-based scorer against a 319-answer reference audit on SoftHier and Tensix (GPT-OSS~120b and Qwen3.8~27B, unassisted and with \texttt{docs-md}): it agrees on 77\% of answers (Cohen's $\kappa = 0.63$), erring upward in 51 of 74 disagreements (making unassisted recall estimates slightly generous). Repeat runs of both models reproduce HAB-Recall within 6 points in 13 of 14 cells (median 2.5 points) and HAB-Exec identically under \texttt{alloy-lookup}. Because HAB runs no kernels, probing all 102 SoftHier and Tensix answers costs \$3--21 per Claude model under \texttt{docs-md} or \texttt{alloy-lookup} and up to \$32 under \texttt{alloy-docs} (Table~\ref{tab:awareness}).

\paragraph{Vendor manuals miss execution-only contracts.}
Raw vendor manuals fail completely on execution-only behavior: across all eight models, \texttt{docs-md} scores 0\% on HAB-Exec (Table~\ref{tab:awareness}). The three SoftHier exceptions under \texttt{alloy-lookup} (both GPT-6 models (67\%) and GPT-OSS~120b (0\%)) reflect omitted contract details in model answers: GPT-6.1~Terra fails to report that widening vector instructions halt GVSoC, and GPT-OSS~120b reports neither the polling hang nor the widening halt.

\paragraph{Unassisted recall tracks blind synthesis and identifies saturated regimes.}
Across all 10 probed targets, unassisted HAB-Recall tracks public native-code volume (Spearman $\rho = 0.32$--$0.81$ across the six models probed on all 10 targets; $p < 0.05$ for GPT-OSS~120b, Qwen3.8~27B, and Kimi~K3.1). On SoftHier, six models \emph{start cold}, scoring 0 on 25--45 of 51 unassisted answers (GPT-OSS~120b, Qwen3.8~27B, Kimi~K3.1, Haiku~5.5, and both GPT-6 models), compared with 5--9 for Sonnet~5.5 and Opus~5.5.

Across the 17 evaluated $(\text{model}, \text{target})$ pairs (four or five models per target, using the $64^3$ task on SoftHier; Qwen3.8~27B's unassisted-only GH200 run is omitted from Figure~\ref{fig:e3-multitarget}), unassisted HAB-Recall correlates with blind matrix Pass@1 (Spearman $\rho = 0.62$, $p = 0.008$). Leaving out any single target preserves $\rho \in [0.51, 0.80]$, and pooling within-target ranks yields $\rho = 0.60$ ($p = 0.011$), though single-target subsets of four to five models lack power on their own ($\rho \in [-0.11, 0.90]$, exact $p \ge 0.08$). High recall is necessary but not sufficient for whole-kernel synthesis: on Tensix, Kimi~K3.1, Haiku~5.5, and Sonnet~5.5 reach 87--91\% unassisted recall yet pass only 0--40\% of unassisted episodes.

Unassisted recall nonetheless cleanly screens out pairs that need no help. On all four pairs reaching $\ge 95\%$ recall (Claude Haiku~5.5 and Sonnet~5.5 on GH200 and MI300A), every unassisted matrix episode passes and documentation does not help (\texttt{alloy-lookup} median $-6$ points). Across the 12 remaining pairs with help runs, the stronger documentation form raises Pass@1 on 9 (median $+36$ points). We treat 95\% as an observed empirical boundary rather than a universal threshold (all four saturated pairs are Claude models on GPUs), and note that below saturation, HAB-Recall does not predict whether documentation helps or hurts: help lowered Pass@1 for GPT-OSS~120b on MI300A (85\% unassisted at 64\% recall) and Sonnet~5.5 on SoftHier (100\% unassisted at 81\% recall). Measuring the exact gain below saturation therefore still requires synthesis.

\paragraph{Catalog design lessons from HAB}
\sloppy Comparing \texttt{docs-md}, \texttt{alloy-docs}, and \texttt{alloy-lookup} on Claude surfaces two concrete requirements for primitive catalogs before a single kernel is generated. First, \emph{rejections must distinguish catalog coverage from hardware absence}. Because Alloy stores only execution-tested rows, \texttt{alloy-lookup} spans a narrower slice of the SDK than raw headers and regressed below \texttt{docs-md} on 34 matched Claude answers; in 24 of those 34 cases, models misread a missing or rejected lookup row as a hardware limitation (concentrated on matrix data types and Tensix FMA, e.g., concluding RedMulE lacks FP8). Second, \emph{static exports must preserve every measured numerical anomaly that manuals omit}. Appending Alloy's catalog page to vendor manuals (\texttt{alloy-docs}) preserves full header coverage and yields the highest mean HAB-Recall on Haiku~5.5 and Sonnet~5.5, yet scored 0/3 on Tensix Q15 across all three Claude models because the generated Tensix page omitted the \texttt{log} row and with it \texttt{log\_tile}'s 0.0165 silicon error (Section~\ref{sec:lookup-interface}).

\section{Alloy: Tested Kernel Primitives Across ISAs}
\label{sec:lookup}

Alloy decouples portable optimization reasoning from target-specific implementation details by giving coding agents one target-neutral abstract machine to plan against and execution-tested native primitives for every target instruction set architecture (ISA). Whole-kernel scheduling remains with the agent in bare native code. Here, \emph{tested} means compiled (and wherever hardware, an emulator, or a simulator exists) executed with a recorded result. Because agents never execute kernels during blind synthesis, primitive test records are the only execution evidence they receive.

Even under one fixed $64{\times}64{\times}64$ tile schedule, targets diverge across staging, data layout, synchronization waits (Figure~\ref{fig:gemm64-teaser}), numerical formats (CDNA3 uses finite, NaN, and unsigned-zero (FNUZ) FP8 versus Hopper's Open Compute Project (OCP) FP8, while SoftHier's RedMulE~\cite{tortorella2022redmule} accumulates only in FP16) and elementary math libraries, which are frequently absent or coarse on accelerators (Section~\ref{sec:math-levels}). Alloy captures these target-specific contracts once per hardware family so every workload reuses them.

\begin{table*}[t]
  \centering\small
  \renewcommand{\arraystretch}{1.04}
  \setlength{\tabcolsep}{3pt}
  \begin{tabularx}{\textwidth}{@{}%
    >{\raggedright\arraybackslash}p{0.13\textwidth}V%
    >{\raggedright\arraybackslash}p{0.04\textwidth}V%
    >{\raggedright\arraybackslash}p{0.25\textwidth}V%
    >{\raggedright\arraybackslash}p{0.165\textwidth}V%
    >{\raggedright\arraybackslash}p{0.2\textwidth}V%
    >{\raggedright\arraybackslash}X@{}}
    \toprule
    \textbf{Target} & \textbf{Class} & \textbf{Scratchpad, Copy \& \texttt{wait} (+ NoC)} & \textbf{Vector / Matrix} & \textbf{Tested Primitives} & \textbf{Types} \\
    \midrule
    Vector ISAs & LSGA & -- (global $\to$ SIMD regs) & SIMD regs / -- & 513 (AVX2 102, AVX-512 90+15$^{\ast}$, Neon 102, SVE 105, RVV 99) & f64--f16, i64/i32 \\ \trow
    Hopper (\texttt{sm\_90a}) & LSLA & SMEM / TMA, \texttt{cp.async} / \texttt{mbarrier}, groups & SIMT / \texttt{wgmma} (async) & 34 (31 + 3 TMA/\texttt{wgmma} tiles) & f64--f16, bf16, OCP FP8 \\ \trow
    CDNA2/3 (\texttt{gfx90a/942}) & LSLA & LDS / LDS load / \texttt{vmcnt}, \texttt{lgkmcnt} & SIMT / MFMA & 34 (31 + 3 LDS/MFMA tiles) & f64--f16, bf16, FNUZ FP8 (CDNA3) \\ \trow
    Tensix (Blackhole) & SDLA & L1 CBs / NoC read/write/mcast / \texttt{noc}, \texttt{cb} & SFPU / Matrix FPU & 39 (77 op--type pairs) & f32, bf16 \\ \trow
    SoftHier~\cite{softhier} (Snitch~\cite{zaruba2021snitch}) & SDLA & TCDM / iDMA~\cite{benz2024idma} (copy/bcast/red) / \texttt{idma} & Spatz~\cite{cavalcante2022spatz} / RedMulE~\cite{tortorella2022redmule} & 25 (20 ops) & f32, f16, bytes \\
    \bottomrule
  \end{tabularx}
  \caption{Five hardware families map onto Alloy's four abstract-machine roles. The agent study evaluates the 132 accelerator primitives, whereas the 513 CPU SIMD primitives are tested but not agent-evaluated. \emph{Class} follows Xu et al.~\cite{xu2026maia}: load/store (LS) or software-defined dataflow (SD) movement, and global (GA) or local (LA) data access. Parentheses give the composition of each count. SMEM: shared memory. TMA: Tensor Memory Accelerator. SIMT: single instruction, multiple threads. LDS: local data share. MFMA: matrix fused multiply-add. CB: circular buffer. NoC: network-on-chip. SFPU: special function unit. TCDM: tightly coupled data memory. $^{\ast}$Fifteen AVX-512 FP16~\cite{intel-avx512fp16} primitives are compile-only.}
  \label{tab:model-map}\label{tab:lookup-coverage}
\end{table*}

\subsection{Abstract Machine}
\label{sec:bp-provide}

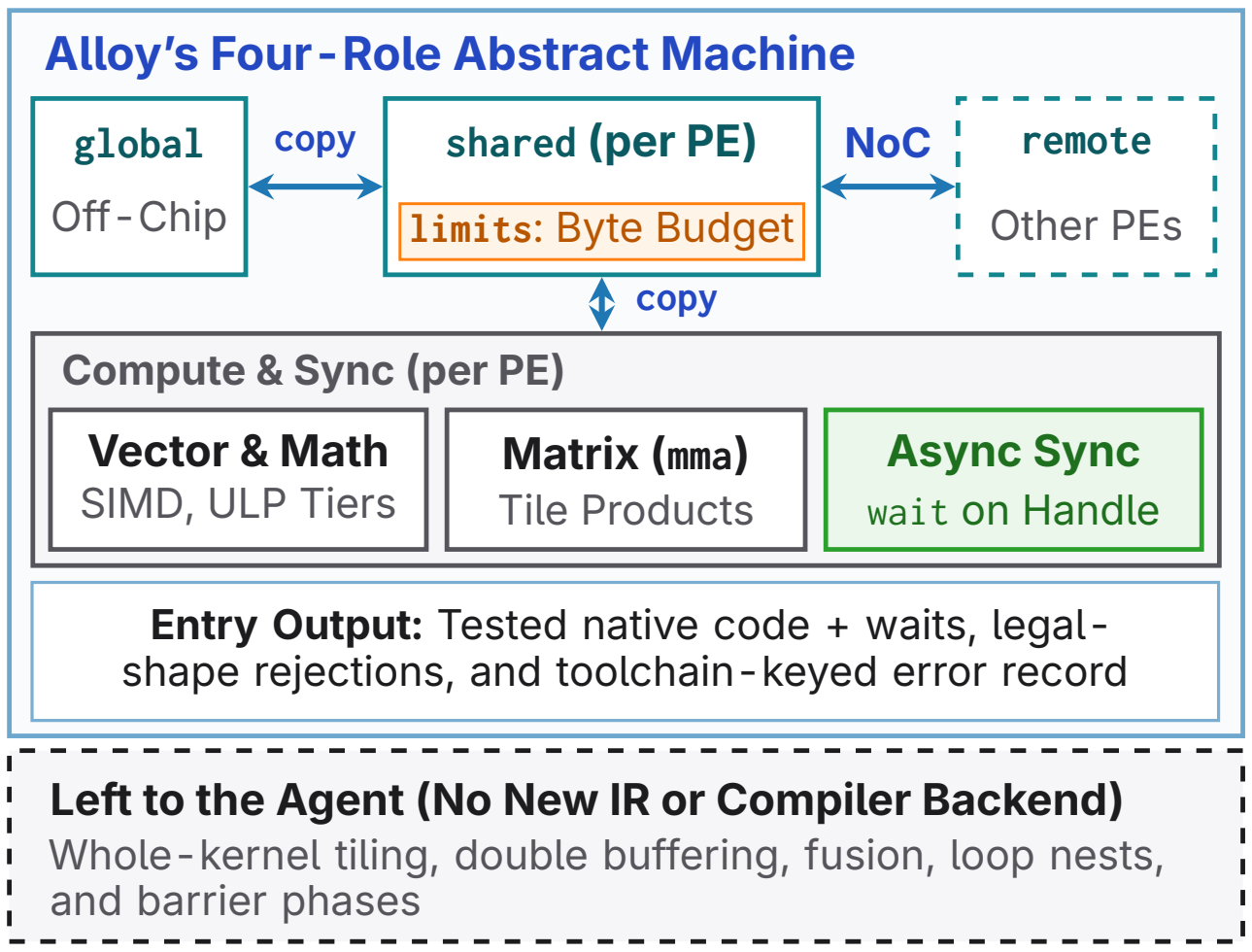
\begin{figure}[t]
  \centering
  \input{figures/hardware_model}
  \vspace{-8pt}
  \caption{Alloy's four-role abstract machine indexes per-primitive contracts (\texttt{global}, \texttt{shared}/\texttt{remote}, \texttt{compute}, \texttt{wait}) across targets while leaving tiling, double buffering, fusion, and loop nests to the agent in bare native code. Teal marks memory (dashed for remote PEs), blue data movement, green synchronization, and orange limits.}
  \Description{Single-column diagram with two stacked boxes. Top box, Alloy's Four-Role Abstract Machine (Per-Primitive Contract), shows off-chip global memory linked via copy to per-PE shared scratchpad with limits byte budget and via NoC to dashed remote PE scratchpads, above three compute and sync boxes: Vector and Math (SIMD plus selectable-ULP), Matrix (mma tile multiply-accumulate), and Async Sync (wait on handle), with a bottom strip listing Tested native code plus waits, legal-shape rejections, and toolchain-keyed error record. Bottom dashed box, Intentionally Left to the Agent (No New IR or Compiler Backend), lists whole-kernel tiling, double buffering, fusion, loop nests, and barrier phases.}
  \label{fig:hardware-model}
\end{figure}

Alloy introduces no compiler intermediate representation (IR) or architecture description language. Instead, a four-role abstract machine (Figure~\ref{fig:hardware-model}) indexes tested native primitives uniformly across targets: (i)~off-chip \texttt{global} memory, (ii)~a software-managed \texttt{shared} scratchpad per processing element (PE), sized via \texttt{limits}, with optional network-on-chip (NoC) \texttt{remote} transfers to other PEs' scratchpads, (iii)~\texttt{compute} on vector/math and matrix (\texttt{mma}) units, and (iv)~asynchronous \texttt{wait} handles. The agent owns all whole-kernel scheduling decisions (tiling, double buffering, fusion, and PE mapping) in native source, whereas intra-PE issuing protocols (such as a Hopper warpgroup for \texttt{wgmma} or Tensix reader/compute/writer cores) reside inside each primitive's tested template and notes.

\subsection{Tested Primitives}
\label{sec:bp-output}

\paragraph{Catalog structure and porting.}
The hand-written Alloy catalog pairs each tested native template with static operand checks and its latest execution test record (Table~\ref{tab:model-map}). Adding a new accelerator requires four steps without modifying the agent loop or query syntax: (i)~map its architectural units onto the four-role schema, (ii)~author per-primitive templates, operand rules, and software lowerings, (iii)~declare asynchronous handles and completion waits, and (iv)~wire a per-entry SDK test runner on hardware or a simulator.

\paragraph{Primitive granularity.}
Each primitive sits deliberately between a raw instruction (which omits operand preparation, layout constraints, and wait protocols) and a complete kernel (which entangles hardware rules with one workload's schedule). A primitive therefore bundles one operation's full contract (instruction sequence, operand setup, and completion wait (Figure~\ref{fig:ask-mapping})) plus optional two-stage copies (\texttt{stage=0|1}). 

\subsection{Queries and Answers}
\label{sec:lookup-interface}

\begin{figure}[t]
  \centering
  \input{figures/ask_mapping}
  \caption{One uniform \texttt{ask} query binds typed operand shapes and layouts to a tested native sequence and completion wait (shown for a $64{\times}64$ Hopper TMA copy with \texttt{b128} swizzle and \texttt{mbarrier} wait). Blue rows issue, and green rows wait.}
  \Description{Single-column figure with three stacked code panels joined by downward arrows. Panel (a), Ask Query, shows two requests: ask sm90 copy --src global:f16:64x64 --dst shared:f16:64x64:row_major:b128, and ask sm90 wait --on mbarrier. A key colors the memory space teal, the type f16 gray, the shape 64x64 rust, and the layout row_major:b128 purple. Wait rows are green. An arrow labeled Alloy Binds the Operands leads to panel (b), Abstract Instruction: sync gets copy X, Y, with X a global f16 64 by 64 tile and Y a shared f16 64 by 64 tile in row_major b128 layout, followed by wait sync. An arrow labeled Alloy Returns the Tested Hopper Code leads to panel (c), NVIDIA Hopper PTX: mbarrier.arrive.expect_tx on the barrier with 8192 bytes (64 times 64 times 2), cp.async.bulk.tensor.2d from the tensor map of X at coordinates j, i into Y completing on the barrier, and a loop on mbarrier.try_wait.parity. Blue rows issue the copy and green rows wait on its handle.}
  \label{fig:ask-mapping}
\end{figure}
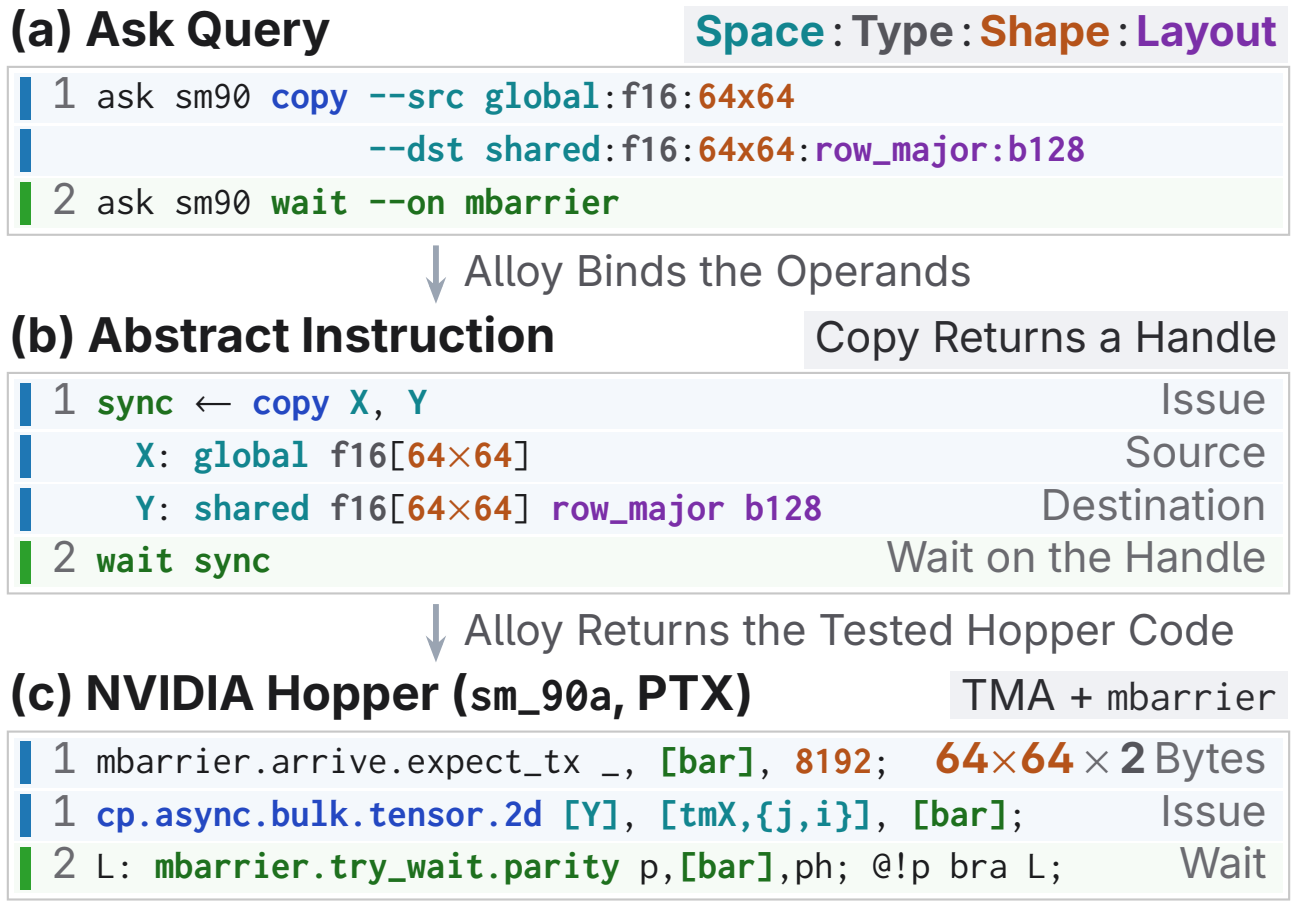

Agents query primitives in abstract-machine terms using one cross-target syntax (illustrated for a Hopper TMA copy in Figure~\ref{fig:ask-mapping}):
\begin{equation}
  \texttt{ask}\;\langle\text{target}\rangle\;\langle\text{op}\rangle\;\langle\text{operands}\rangle\;[\texttt{stage=}s],
  \label{eq:ask}
\end{equation}
where each operand specifies a memory space, data type (Table~\ref{tab:model-map}), shape, and optional layout and swizzle. Sequences of requests use \texttt{ask\_all}, where copies may carry double-buffer stage $s\in\{0,1\}$.

\paragraph{Resolution, lowerings, and rejections.}
Every query resolves in fixed order: Alloy returns a matching native primitive, else a tested software lowering (such as $-\max(-x)$ for Tensix \texttt{reduce\_min} or SoftHier \texttt{iDMA} staging), else an \texttt{infeasible} rejection naming the violated constraint and a legal alternative. Uncovered requests return the same status with a distinct reason code, and underspecified queries (omitting layouts or output types) resolve to the row's default template. Each contract scopes to a single operation call; inter-call hardware state transitions (such as Tensix unpacker format switches) and whole-kernel problem sizes remain outside the contract unless noted in an entry (Sections~\ref{sec:motivation}, \ref{sec:pretraining}, and~\ref{sec:rq2}).

\paragraph{Sequence checks and toolchain-keyed test records.}
For declared request lists, \texttt{ask\_all} optionally verifies producer--consumer layout compatibility and completion waits prior to reads, omitting the schedule-coupled rules in Table~\ref{tab:simplifications}. Every response attaches a toolchain-keyed \emph{test record}: status (\texttt{run}, \texttt{compiled}, or \texttt{unverified}) and measured numerical error, keyed by target, SDK, compiler, flags, and platform (extending Veit's per-silicon records~\cite{veit2026kernelcontracts}). Any toolchain upgrade invalidates stale records and keeps records for the simulator's \texttt{tt-metal}~0.8x image and for \texttt{tt-metal}~0.63, the Blackhole SDK and the API graded in Section~\ref{sec:evaluation}, disjoint.

\paragraph{Static catalog export (\texttt{alloy-docs}).}
To separate verified content from interactive delivery, a generator script queries the lookup over a fixed cross-target operation list (\texttt{f16}, \texttt{f32}, \texttt{i32}) and emits one Markdown catalog page containing the abstract machine, scratchpad limits, and each answerable row's code, test record, and notes, which is appended to the vendor manuals. The list omitted \texttt{log}, so the Tensix page lacked \texttt{log\_tile}'s silicon error record.

\begin{table*}[t]
  \centering\small
  \renewcommand{\arraystretch}{1.04}
  \setlength{\tabcolsep}{3.5pt}
  \begin{tabularx}{\textwidth}{@{}%
    >{\raggedright\arraybackslash}p{0.15\textwidth}V%
    >{\raggedright\arraybackslash}p{0.24\textwidth}V%
    >{\raggedright\arraybackslash}p{0.34\textwidth}V%
    >{\raggedright\arraybackslash}X@{}}
    \toprule
    \textbf{Target} & \textbf{Hardware \& Scratchpad} & \textbf{(Dual-)GEMM / Attention / Graupel} & \textbf{Reference Baselines} \\
    \midrule
    SoftHier (GVSoC) & 4 clusters, 4\,MiB TCDM, RedMulE ($128{\times}32$ array) & $M{=}N{=}K{=}1024$ ($2.5\times$ TCDM) and $M{=}N{=}K{=}64$ f16 / $h{=}1$, $L{=}128$, $d{=}64$ f16 / 1,024 cells f32 & RedMulE tiles at $1024^3$ (GEMM $D{=}1.5AB{+}1.2C$ with vector epilogue 2,211, Dual-GEMM $C{=}AB$, $E{=}AD$ 973\,$\mu$s), $64^3$ (1.32, 1.46\,$\mu$s), Attn (10.6\,$\mu$s), Graupel (140.7\,$\mu$s) \\ \trow
    GH200 \& MI300A & 132 SMs (227\,KiB) / 228 CUs (64\,KiB LDS) & $M{=}N{=}K{=}4096$ f16 / $h{=}16$, $L{=}4096$, $d{=}64$ f16 / 2.95M cells f32 & cuBLASLt, hipBLASLt, ref.\ CUDA/HIP \\ \trow
    Tensix (\texttt{ttsim}) & Blackhole mesh, 1.5\,MiB L1/core & $M{=}N{=}K{=}512$ bf16/f32 / $h{=}1$, $L{=}512$, $d{=}64$ / 1,024 cells f32 (L1-pressured) & None (correctness only) \\
    \bottomrule
  \end{tabularx}
  \caption{The evaluation spans four accelerators (SoftHier in GVSoC, NVIDIA GH200, AMD MI300A, and Tenstorrent Tensix in \texttt{ttsim}, correctness only) across GEMM, Dual-GEMM, Attention, and ICON Graupel microphysics against vendor and expert baselines. Abbreviations: SM (streaming multiprocessor), CU (compute unit), $h$ (attention heads), $L$ (sequence length), $d$ (head dimension).}
  \label{tab:setup}
\end{table*}

\subsection{Elementary Math}
\label{sec:math-levels}

Elementary functions share the same lookup interface as data movement and \texttt{mma}. Where a target lacks vector math or ships coarse hardware routines, Alloy provides inline polynomial kernels across up to six accuracy tiers (\texttt{strict} through \texttt{fast}), returning the fastest tier whose test record meets the caller's bound in units in the last place (ulp) or absolute error. SoftHier has no usable math library (newlib calls halt cores), so Alloy supplies libm-free RVV \texttt{exp} (0.89~ulp), \texttt{log} (0.91~ulp), and rounding lowerings. On Blackhole silicon (\texttt{tt-metal}~0.63), the SDK's \texttt{log\_tile} reaches 0.0165 maximum absolute error, whereas Alloy's SFPU lowering cuts the error 54,000-fold to $3.05\times10^{-7}$ (3.79~ulp). Section~\ref{sec:rq3} evaluates whether blind agents invoke these lowerings on ICON Graupel microphysics~\cite{zangl2015icon, horold2026performance}.

\subsection{Scope, Cost, and Restrictions}
\label{sec:limitations}

Alloy ships no compiler backend or autotuner: loop schedules, host code, and compiler flags remain with the agent. Alloy validates every returned primitive, math accuracy over stated input ranges, and declared \texttt{ask\_all} sequences. Because whole-kernel composition lives outside the catalog, Alloy offers no whole-kernel race or deadlock guarantee; the offline judge grades full kernels. Table~\ref{tab:simplifications} summarizes the five schema simplifications that keep the query interface compact and where each omitted detail resides.

\begin{table}[t]
  \centering\small
  \renewcommand{\arraystretch}{1.04}
  \setlength{\tabcolsep}{2.2pt}
  \begin{tabularx}{\columnwidth}{@{}>{\raggedright\arraybackslash}p{0.29\columnwidth}V>{\raggedright\arraybackslash}p{0.34\columnwidth}V>{\raggedright\arraybackslash}X@{}}
    \toprule
    \textbf{Simplification} & \textbf{Dropped Fact} & \textbf{Kept In} \\
    \midrule
    One scratchpad/PE & intra-PE thread assignments & template \& notes \\ \trow
    Scratchpad \texttt{limits} only & DST tiles, reg.\ budgets & notes \& rejections \\ \trow
    Bufferless requests & WAR on reused buffer & \texttt{ask\_all} stage, judge \\ \trow
    No \texttt{mbarrier} phases & cross-iter.\ phase parity & wait template, judge \\ \trow
    One op per primitive & schedule-coupled rules & agent, judge \\
    \bottomrule
  \end{tabularx}
  \caption{Five schema simplifications keep Alloy's query surface small by placing intra-PE threading, secondary capacities, and schedule-coupled rules in primitive templates, rejections, or the offline judge. WAR: write-after-read.}
  \label{tab:simplifications}
\end{table}

Porting an accelerator family is compact and paid once per target: excluding blanks, comments, and tests, each hand-written catalog takes 968--1,594 lines of code (968 shared by Hopper CUDA and CDNA2/3 HIP, 1,201 for SoftHier, and 1,594 for Tensix, plus 168--519 lines of target tests).

\begin{figure*}[t]
  \centering
  \includegraphics[width=\linewidth]{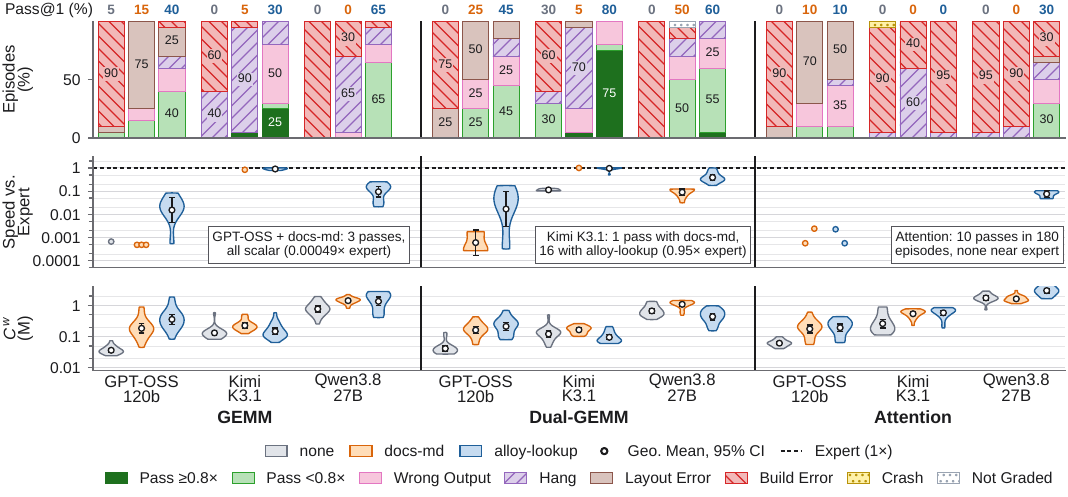}
  \caption{On SoftHier ($64^3$ GEMM/Dual-GEMM, $L{=}128$ Attention), \texttt{alloy-lookup}~\symlookup{} cuts Kimi~K3.1 hangs from 73\% to 8\% ($p=1.3\times10^{-13}$) and lifts Qwen3.8~27B matrix Pass@1 from 25\% to 62.5\%. Top: outcome shares of 20 episodes (green pass, other colors failures) and Pass@1 ($\uparrow$). Middle: passing-episode speed vs.\ expert ($\uparrow$, log scale, violins with geometric mean and 95\% CI, dots for $<4$ passes). Bottom: per-episode $C^{w}$ in millions ($\downarrow$). Configurations: \texttt{none}~\symnone{}, \texttt{docs-md}~\symdocs{}, \texttt{alloy-lookup}~\symlookup{}.}
  \Description{Double-column figure with three rows over three kernel groups, GEMM, Dual-GEMM, and Attention. Each group has columns for GPT-OSS 120b, Kimi~K3.1, and Qwen3.8 27B, each with none in gray, docs-md in orange, and alloy-lookup in blue. Top row: 100 percent stacked outcome bars with Pass@1 above each bar. Dark green is a pass at 0.8x the expert or faster, light green a slower pass, then wrong output (pink), hang (purple, hatched), layout error (brown), build error (red, hatched), and crash (orange, dotted). Middle row: log-scale speed of passing episodes relative to the expert with a dashed line at 1x, as violins with geometric mean and 95 percent interval or as dots for fewer than 4 passes. Bottom row: violin plots of weighted token cost C^w per episode in millions.}
  \label{fig:e3-core}
\end{figure*}

\section{Experimental Setup}
\label{sec:agents}

Our agent study measures what execution-tested primitives add over raw vendor manuals and unassisted generation, and how the delivery form affects accuracy, speed, and token cost. Following HPCAgent-Bench~\cite{hpcagentbench}, agents synthesize kernels \emph{blind} -- compiling code but never executing kernels on the target or seeing judge inputs -- and an offline judge grades every submission. Withholding execution feedback isolates supplied architectural knowledge from trial-and-error search, avoids the search-algorithm confounds of live optimization loops~\cite{hong2025autocomp,zhang2026accelopt,liao2025kernelevolve,chun2026npuloop,saba2026cutegen}, and reflects the high cost of cycle-accurate simulation (4.6\,min per SoftHier grade at $M{=}N{=}K{=}1024$ in GVSoC).

\paragraph{Configurations and ablations.}
All configurations share one fixed agent loop, compiler stack, and 2.5M-token budget, with neutral prompts listing available commands without prescribing a workflow~\cite{hpcagentbench}. \texttt{none} provides only the task prompt. \texttt{docs-md} supplies raw, untested, section-indexed vendor Markdown (3,796 lines for SoftHier) via file search and read tools. \textbf{\texttt{alloy-docs}} appends Alloy's 1,148-line SoftHier catalog as one static Markdown page to \texttt{docs-md}, whereas \textbf{\texttt{alloy-lookup}} replaces the manuals with interactive on-demand queries against the same catalog. Thus \texttt{alloy-docs} differs from \texttt{docs-md} only by the appended catalog page, while \texttt{alloy-docs} and \texttt{alloy-lookup} compare the two deployment modes a practitioner would choose (appending verified primitives to existing manuals vs.\ replacing manuals with lookup). Every configuration except \texttt{none} shares one compile-only check, so \texttt{docs-md} adds both manuals and compile feedback over \texttt{none}.

Three ablations isolate specific delivery details: \texttt{alloy-raw} (raw tested snippets without wrapper notes), \texttt{alloy-nocheck} (lookup without \texttt{ask\_all} sequence checking), and \texttt{docs-waitnote} (adding only the blocking-wait comment to \texttt{docs-md}, evaluated over 20 episodes per kernel on Haiku~5.5 Dual-GEMM and Sonnet~5.5 GEMM/Dual-GEMM at $1024^3$, and 10 episodes per kernel on Kimi~K3.1 GEMM/Dual-GEMM at $64^3$).

\paragraph{Targets, models, and hypotheses.}
Table~\ref{tab:setup} summarizes the four evaluated accelerators, workloads, and reference baselines, with 20 episodes per cell (model, configuration, kernel). Five models run full kernel synthesis: open-weight Kimi~K3.1, GPT-OSS~120b, and Qwen3.8~27B (default reasoning enabled; 240 SoftHier episodes each across GEMM, Dual-GEMM, and Attention under four configurations), and closed-weight Claude Haiku~5.5 and Sonnet~5.5 (adaptive thinking, \texttt{effort=medium}). Opus~5.5, GPT-6~Luna, and GPT-6.1~Terra ran HAB only (Section~\ref{sec:motivation}). On SoftHier, all five synthesis models run $64^3$, which fits in one cluster's TCDM and tests RedMulE and wait usage; Haiku~5.5 and Sonnet~5.5 also run $1024^3$, which exceeds TCDM by $2.5\times$ and tests multi-tile capacity management within a 1\,h GVSoC timeout (Kimi~K3.1 also ran $1024^3$ at 10 episodes in each of 7 cells, passing 1/70). Cross-target comparisons remain descriptive due to SDK maturity and silicon-vs.-simulator differences. We test two hypotheses:
\begin{enumerate}[label=\textbf{H\arabic*.},ref=H\arabic*,nosep]
  \item \label{hyp:tool} \textbf{Tested primitives vs.\ vendor manuals:} On scarce-code targets, \texttt{alloy-lookup} raises $\text{fast}_{0.8}$ and hardware-unit adoption over \texttt{docs-md} while shifting failures away from layout errors and hangs.
  \item \label{hyp:form} \textbf{Readiness and delivery economics:} High unassisted HAB-Recall identifies pairs that need no documentation on code-abundant GPUs; on compact catalogs, verified content lets static \texttt{alloy-docs} match \texttt{alloy-lookup} in pass rate and speed on strong models; and interactive \texttt{alloy-lookup} reduces token cost per passing kernel while testing whether on-demand retrieval also aids weaker models or capacity-pressured cold starts.
\end{enumerate}

\paragraph{Grading and metrics.}
Each \emph{episode} is one agent attempt yielding one submitted kernel within the 2.5M-token budget (no wall-time cap; missing or ungraded episodes count as failures). Matrix evaluations pool GEMM and Dual-GEMM (40 episodes per configuration), with Attention adding 20 more. SoftHier grades in GVSoC (1\,h timeout) on fixed-seed $[-1,1]$ inputs against a float64 reference $r$ under task-stated tolerances: $\max_i|y_i-r_i|\le 10^{-3}\max_i|r_i|$ for matrix kernels ($2\times10^{-3}$ for Attention) and $|y_i-r_i|\le 10^{-5}+10^{-3}|r_i|$ elementwise for Graupel. Because \texttt{ttsim} models no Tensix timing, Tensix kernels (\texttt{tt-metal}~0.63 API) are graded for correctness only; episodes where \texttt{ttsim} stops on unmodeled functionality or hits its 4\,h limit are marked \emph{unknown} and kept in the denominator as non-passes. On GH200 and MI300A silicon, the judge alternates candidate and expert runs (10 timed calls per side per pass~\cite{mytkowicz2009producing}) and applies a job-stratified van Elteren test ($\alpha=0.05$), crediting non-significant speed differences at $1.0\times$ and retaining significant ones~\cite{hoefler2015benchmarking,hpcagentbench}. Primary outcomes are \emph{Pass@1}~\cite{chen2021codex} and \emph{$\text{fast}_{0.8}$} (share passing at $\ge 0.8\times$ expert speed~\cite{ouyang2025kernelbench}); cost metrics are raw tokens, weighted token cost $C^{w}$ (Table~\ref{tab:awareness}), and API spend.

\paragraph{Statistical methodology.}
Proportions carry 95\% Wilson intervals and two-sided Fisher exact tests ($\alpha=0.05$, uncorrected unless noted). Applying Holm correction across the 24 primary Fisher tests in Section~\ref{sec:evaluation} retains every test with $p\le0.0033$, dropping GPT-OSS~120b GH200 \texttt{alloy-lookup} ($p=0.013$), Kimi~K3.1 Tensix ($p=0.027$), and both \texttt{docs-waitnote} tests ($p=0.032$ and $0.036$). Because episodes within one launch share serving conditions, we also check sensitivity under a $2.3\times$ binomial variance inflation factor (the empirical design effect across five Kimi~K3.1 SoftHier GEMM launches ranging from 6 to 15 of 20 passes): Kimi~K3.1's hang reduction ($p=1.8\times10^{-6}$) and $\text{fast}_{0.8}$ lift ($p=0.0013$), GPT-OSS~120b's GH200 \texttt{docs-md} gain ($p=0.038$), and Haiku~5.5's $1024^3$ Dual-GEMM lift ($p=0.020$) all remain significant under variance inflation and survive Holm correction on the uninflated Fisher tests.

\begin{figure*}[t]
  \centering
  \includegraphics[width=\linewidth]{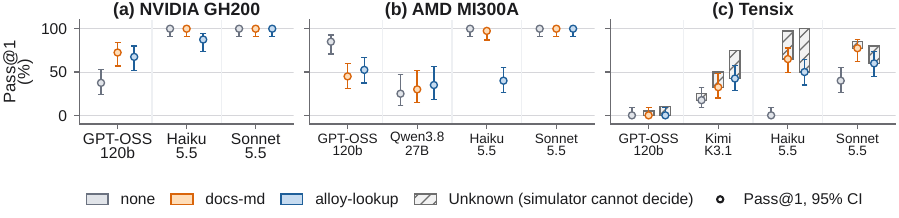}
  \vspace{-6pt}
  \caption{Compile-checked help lifts Tensix Pass@1 over \texttt{none}, whereas on GPUs Claude models pass 100\% unassisted and help can lower Pass@1. Each circle, colored by configuration (\texttt{none}~\symnone{}, \texttt{docs-md}~\symdocs{}, \texttt{alloy-lookup}~\symlookup{}) is Pass@1 (\%, $\uparrow$) of one model and configuration over 40 GEMM and Dual-GEMM episodes (20 for the GEMM-only Qwen3.8~27B MI300A markers), with 95\% Wilson whiskers. Tensix is graded for correctness only in \texttt{ttsim}, and hatched gray bars \symunknown{} span the 73 of 480 episodes it cannot decide, so a Tensix marker is a lower bound.}
  \Description{Three-panel scatter plot of Pass@1 from 0 to 100 percent on the y axis, one group of three side-by-side markers per model on the x axis: all as circles colored gray for none, orange for docs-md, and blue for alloy-lookup, each with a vertical 95 percent Wilson interval. Panel (a) NVIDIA GH200 shows GPT-OSS 120b, Haiku 5.5, and Sonnet 5.5. Panel (b) AMD MI300A shows GPT-OSS 120b, Qwen3.8 27B, Haiku 5.5, and Sonnet 5.5. Panel (c) Tenstorrent Tensix (correctness only, simulated with ttsim) shows GPT-OSS 120b, Kimi~K3.1, Haiku 5.5, and Sonnet 5.5, with a hatched gray bar above each marker that has episodes ttsim cannot decide.}
  \label{fig:e3-multitarget}
\end{figure*}
\section{Evaluation}
\label{sec:evaluation}
\label{sec:e3-results}

Having evaluated pre-synthesis readiness in Section~\ref{sec:motivation} (Claim~(i)), we now test H1 on scarce-code targets (Section~\ref{sec:rq1}), contrast code-abundant GPUs against Tensix (Section~\ref{sec:pretraining}), evaluate delivery form and H2 (Section~\ref{sec:rq2}, Claim~(ii)), report token and API cost savings (Section~\ref{sec:rq4}, Claim~(iii)), and summarize threats to validity (Section~\ref{sec:threats}).

\begin{figure*}[t]
  \centering
  \includegraphics[width=\linewidth]{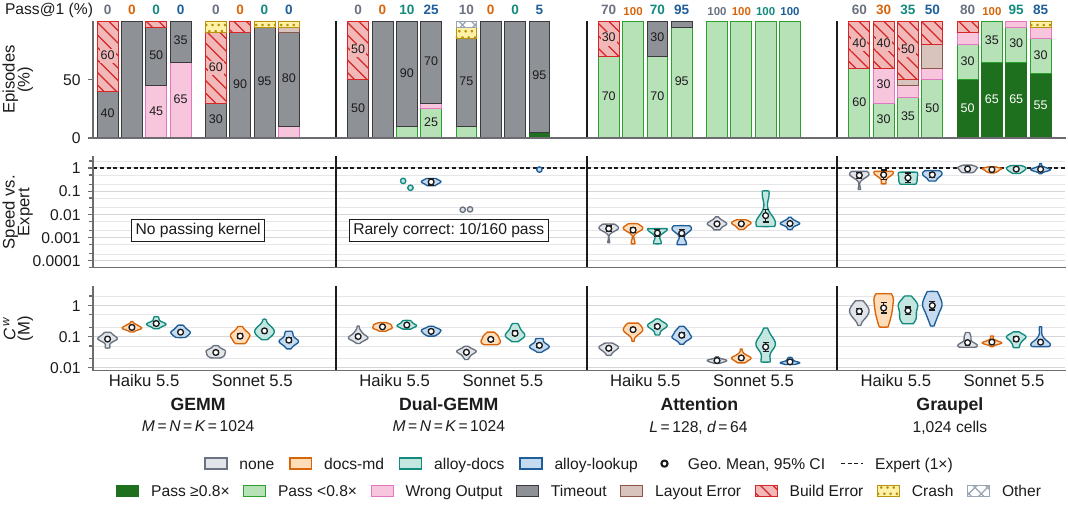}
  \vspace{-6pt}
  \caption{Under $1024^3$ SoftHier capacity pressure, \texttt{alloy-lookup}~\symlookup{} lifts Haiku~5.5 Dual-GEMM Pass@1 to 25\% (5/20) against 2/80 pooled over \texttt{none}~\symnone{}, \texttt{docs-md}~\symdocs{}, \texttt{alloy-docs}~\symadocs{}, and the unplotted \texttt{docs-waitnote} ($p=0.0033$), but not over \texttt{alloy-docs} alone ($p=0.41$). Rows show outcome shares with Pass@1 ($\uparrow$), passing-episode speed vs.\ expert ($\uparrow$, log scale, violins with geometric mean and 95\% CI, dots for $<4$ passes, dashed line at expert speed), and $C^{w}$ per episode ($\downarrow$), with 20 episodes per configuration and kernel. Graupel speed is relative to the 140.7\,\textmu s reference. Timeout marks a kernel past the 1\,h GVSoC budget.}
  \Description{Stacked outcome bars for Claude Haiku 5.5 and Sonnet 5.5 on four SoftHier kernels (GEMM and Dual-GEMM at M=N=K=1024, Attention with sequence length 128 and head dimension 64, and Graupel), four configurations each, with Pass@1 printed above every bar. Segments give the shares of passes, timeouts (gray), build errors, crashes, and wrong outputs.}
  \label{fig:claude-softhier}
\end{figure*}

\subsection{Tested Primitives on Scarce-Code Targets}
\label{sec:rq1}

\paragraph{Failure-mode shift on SoftHier.}
The judge classifies every failed episode by its first error---build, layout (invalid shape, stride, or address), hang, crash, or wrong output---which we audited across every failing kernel and grader log. Unassisted open-weight models fail primarily at compilation, passing C pointers where SoftHier expects 64-bit addresses or inventing SDK and RVV symbols (Figure~\ref{fig:e3-core}). Supplying \texttt{docs-md} eliminates most build errors across all three models (all $p<10^{-7}$), but exposes the two unstated runtime contracts probed by HAB-Exec (Section~\ref{sec:motivation}): Kimi~K3.1 polls the blocking \texttt{flex\_redmule\_wait()} in an infinite loop (Q10, 42 of 60 episodes), and 73\% of its kernels hang, while Claude models emit widening and narrowing vector conversions (\texttt{vfwcvt}, \texttt{vfncvt}) that halt GVSoC's vector unit (Q6), accounting for 33 of their 34 \texttt{docs-md} failures at $64^3$.

By stating both contracts explicitly, \texttt{alloy-lookup} cuts Kimi~K3.1's hangs from 73\% to 8\% ($p=1.3\times10^{-13}$) and lifts Qwen3.8~27B matrix Pass@1 from 10/40 to 25/40 ($p=1.4\times10^{-3}$). For GPT-OSS~120b, the raw Pass@1 increase over \texttt{docs-md} falls short of significance ($p=0.087$), but Pass@1 obscures hardware adoption: every \texttt{docs-md} pass falls back to scalar C, whereas 14 of 17 \texttt{alloy-lookup} matrix passes invoke RedMulE and run 40--142$\times$ faster.

\paragraph{Expert speed and the scheduling ceiling.}
Across pooled SoftHier GEMM and Dual-GEMM (40 episodes per configuration), tested primitives lift Kimi~K3.1's $\text{fast}_{0.8}$ rate from 5\% with \texttt{docs-md} to 55\% with \texttt{alloy-docs} ($p=1.1\times10^{-6}$) and 50\% with \texttt{alloy-lookup} ($p=8.3\times10^{-6}$). Most of this lift comes from Dual-GEMM (GEMM alone is non-significant, $p=0.18$; Figure~\ref{fig:e3-core} plots the 6/20 \texttt{alloy-lookup} GEMM launch at the low end of the launch variance noted in Section~\ref{sec:threats}). Performance tracks matrix-engine utilization directly: all 123 Kimi~K3.1 episodes reaching $\ge 0.8\times$ invoke RedMulE, whereas 249 of 402 Claude passes at $64^3$ and $L{=}128$ avoid RedMulE and only 2 of the 402 reach $0.8\times$. Yet tested primitives enable optimization without replacing it: GPT-OSS~120b never reaches expert speed, and no blind Attention episode across all five models reaches $\text{fast}_{0.8}$, even though Sonnet~5.5 passes 100\% of Attention episodes (Figure~\ref{fig:claude-softhier}). H1 therefore holds for Kimi~K3.1 on pooled GEMM/Dual-GEMM and for RedMulE adoption on GPT-OSS~120b, while Attention marks the scheduling ceiling where whole-kernel search remains necessary.

\paragraph{Elementary math on Graupel.}
\label{sec:rq3}
ICON Graupel exercises FP32 \texttt{exp}, fractional powers, and \texttt{sqrt} without \texttt{mma}. Although GPT-OSS~120b matches or beats both GPU references, it passes 0/60 SoftHier episodes: it hand-rolls its own approximations in all 60 kernels and never retrieves Alloy's verified lowerings (only one lookup episode even queries \texttt{exp}, under a nonexistent name). Claude models likewise hand-roll math rather than querying Alloy, yet pass SoftHier Graupel across all configurations using accurate range reduction and polynomials (30--60\% Haiku~5.5, 80--100\% Sonnet~5.5, Figure~\ref{fig:claude-softhier}). Graupel thus reveals a behavioral limit: when agents believe they already know scalar math from pretraining, they rarely query optional math lowerings.

\subsection{Documentation Helps Only Where Pretraining Is Thin}
\label{sec:pretraining}

\paragraph{Code-abundant GPUs.}
On GH200 and MI300A, Claude Haiku~5.5 and Sonnet~5.5 pass 100\% of matrix episodes unassisted (Figure~\ref{fig:e3-multitarget}), and adding documentation can hurt when models blindly copy lookup defaults. Haiku~5.5's MI300A regression under \texttt{alloy-lookup} ($p=7.7\times10^{-10}$) traces directly to underspecified queries: the returned f16 MFMA template defaults to $AB^{T}+C$ with an f32 output and a 64-bit lane bit cast, whereas the task passes $B$ as $K{\times}N$ and expects f16. Fixing those copied defaults alone makes 23 of Haiku's 24 failing kernels pass. Attention and Graupel follow the same split: on both GPUs, Claude passes 95--100\% of episodes in every configuration and GPT-OSS~120b 55--100\%, whereas on Tensix Sonnet~5.5 passes up to 11/20 Attention and 16/20 Graupel episodes and every other model at most 4/20.

For GPT-OSS~120b on GPUs, the compile check timed out in most calls (461 of 543 on MI300A, 543 of 583 on GH200, builds exceeding the 300--600\,s check limit), so its assisted GPU runs reflect a degraded check. Under \texttt{docs-md}, MI300A Pass@1 drops from 34/40 to 18/40 ($p=3.4\times10^{-4}$, beyond the no-gain effect of added context files on familiar targets~\cite{gloaguen2026agentsmd,arman2026compactdocs}) as kernels write f32 outputs or exceed 1,024 threads per block. On GH200, both help forms raise Pass@1 ($p=0.0032$ and $p=0.013$) only because GPT-OSS~120b retreats from tensor cores to slow scalar tiles at 0.009--0.015$\times$ cuBLASLt. Across all blind GPU matrix runs in Figure~\ref{fig:e3-multitarget}, no kernel reaches $0.8\times$ vendor BLAS (best $0.786\times$).

\paragraph{Scarce-code Tensix.}
On Tensix, compile-checked documentation lifts Pass@1 over \texttt{none} for every model that passes at all (Figure~\ref{fig:e3-multitarget}). Without help, 95 of 240 episodes fail to compile because they invoke the older five-argument \texttt{matmul\_tiles} rejected by \texttt{tt-metal}~0.63; GPT-OSS~120b fails every episode by calling absent APIs or sizing circular buffers beyond the 1.5\,MiB L1. With \texttt{alloy-lookup}, Kimi~K3.1 rises from 18\% to 43\% ($p=0.027$), and every documentation form lifts Haiku~5.5 and Sonnet~5.5 from 0\% and 40\% to 50--78\%.

\paragraph{Inter-call state transitions on Tensix GEMM\@.}
On Claude Tensix GEMM, \texttt{alloy-lookup} initially trailed \texttt{docs-md} due to a single missing inter-call state transition. Because GEMM accumulates an f32 $C$ tile onto bf16 products, all 67 passing GEMM kernels (Claude and Kimi~K3.1, reruns included) reconfigure the unpacker's source format before copying $C$, whereas none of the 87 kernels omitting the switch passes; \texttt{alloy-lookup} listed call signatures without this preceding switch, leaving kernels stuck on \texttt{ttsim}'s unimplemented unpack path. Dual-GEMM requires no format switch, and both Claude models pass 40/40 under \texttt{docs-md} and \texttt{alloy-lookup}. Patching the missing switch makes 32 of 33 patchable non-passing Claude lookup GEMM kernels pass. Figure~\ref{fig:e3-multitarget} reports the original submitted catalog; when we add the switch (as in the released catalog), gains follow retrieval: Haiku~5.5 retrieves the note in all 60 fresh episodes and jumps from 0/20 to 60/60, Kimi~K3.1 rises from 7/20 to 11/20, and Sonnet~5.5---which queries it in 2 of 60---passes 10/60. Primitive catalogs must therefore encode required inter-call hardware state transitions alongside per-call signatures.

\subsection{Hardware Awareness and the Delivery Form}
\label{sec:rq2}

\paragraph{Verified content beats tool ceremony on strong models.}
On compact catalogs paired with strong models, appending the 1,148-line static catalog (\texttt{alloy-docs}) matches interactive lookup (\texttt{alloy-lookup}), even though \texttt{alloy-lookup} omits vendor manuals. On SoftHier GEMM and Dual-GEMM, Kimi~K3.1 achieves 55\% (22/40) $\text{fast}_{0.8}$ with \texttt{alloy-docs}---statistically indistinguishable from \texttt{alloy-raw} (25/40), \texttt{alloy-nocheck} (27/40), and a same-build \texttt{alloy-lookup} control (23/40; all $p\ge0.36$), showing no pass-rate benefit from \texttt{ask\_all} sequence checking. Likewise, \texttt{alloy-docs} lifts Qwen3.8~27B matrix Pass@1 from 25\% to 75\% ($p=1.5\times10^{-5}$), matching \texttt{alloy-lookup} (62.5\%, $p=0.34$). These ties confirm that the verified contracts of Section~\ref{sec:rq1}---not interactive tool orchestration---drive the accuracy and speed leap. Injecting only the blocking-wait comment into \texttt{docs-md} (\texttt{docs-waitnote}) lifts Kimi~K3.1's $64^3$ $\text{fast}_{0.8}$ from 5\% (2/40) to 25\% (5/20, $p=0.036$), moving partway toward \texttt{alloy-docs}'s 22/40 ($p=0.032$).

\paragraph{Capacity pressure ($1024^3$ vs.\ $64^3$) and weaker models.}
At $64^3$, where tiles fit inside TCDM, Haiku~5.5 rises from 22/40 unassisted to 39/40 with \texttt{alloy-lookup} ($p=8\times10^{-6}$) and 34/40 with \texttt{alloy-docs} ($p=0.11$ vs.\ lookup), while Sonnet~5.5 passes 40/40 unassisted but drops to 24/40 under \texttt{docs-md} because of Q6 widening-conversion halts and passes 37/40 with either Alloy form. Under $1024^3$ capacity pressure (Figure~\ref{fig:claude-softhier}), Haiku~5.5 Dual-GEMM passes 5/20 episodes with \texttt{alloy-lookup} versus 2/80 pooled baselines ($p=0.0033$). Pairwise, \texttt{alloy-lookup} gives $p=0.047$ against each 0/20 baseline and $p=0.41$ against \texttt{alloy-docs} (2/20), with no pairwise comparison surviving Holm correction over these four tests ($p\ge0.19$). Mechanistically, \texttt{docs-md} and \texttt{docs-waitnote} leave Haiku~5.5 writing scalar code that exceeds the 1\,h budget, whereas both Alloy forms move it onto $64^3$ RedMulE tiles that account for all its passes. Sonnet~5.5 times out in 74/80 $1024^3$ matrix episodes under both Alloy forms because 68 of those kernels issue oversized RedMulE jobs (a dimension above 128, e.g., $256{\times}1024{\times}64$, whereas the expert issues $128^3$ jobs and Alloy's per-call checks do not cap job size); across models, 155 of 161 graded $1024^3$ kernels issuing such jobs time out. On GPT-OSS~120b---the sole synthesis model below 100\% SoftHier HAB-Exec under \texttt{alloy-lookup} (0\%)---interactive lookup lifts 60-episode Pass@1 from 15\% with \texttt{alloy-docs} (7 of 9 matrix passes scalar) to 32\% (14 of its 17 matrix passes on RedMulE), just short of significance ($p=0.051$).

\paragraph{Verdict on H2.}
H2 holds cleanly for its core predictions: saturated unassisted HAB-Recall identifies GPU pairs that need no documentation, and verified content allows static \texttt{alloy-docs} to tie \texttt{alloy-lookup} in pass rate and speed on strong models over compact catalogs. By contrast, interactive lookup does not establish a statistically significant pairwise pass-rate advantage over \texttt{alloy-docs}, and HAB-Exec alone does not separate the two delivery forms. Interactive lookup's decisive advantage over appended static docs is economic: matching speed at $4.9\times$ lower weighted token cost per passing kernel (Section~\ref{sec:rq4}).

\begin{table*}[t]
  \centering\small
  \renewcommand{\arraystretch}{1.0}
  \setlength{\tabcolsep}{2.2pt}
  \begin{tabularx}{\textwidth}{@{}>{\raggedright\arraybackslash}p{0.215\textwidth}V>{\raggedright\arraybackslash}p{0.205\textwidth}V>{\raggedright\arraybackslash}p{0.105\textwidth}V>{\raggedright\arraybackslash}p{0.175\textwidth}V>{\raggedright\arraybackslash}p{0.085\textwidth}V>{\raggedright\arraybackslash}X@{}}
    \toprule
    \textbf{System} & \textbf{Eval Hardware} & \textbf{Output} & \textbf{Knowledge Source} & \textbf{1st Valid} & \textbf{Verification \& Opt.} \\
    \midrule
    \multicolumn{6}{@{}l}{\emph{Execution-loop, memory, and post-trained kernel agents}} \\
    Kevin~\cite{baronio2026kevin} / CUDA-L1~\cite{li2026cudal1} & NVIDIA GPU (1) & Bare CUDA & Target RL weights & Live loop & Live exec.\ + RL \\ \trow
    KernelCraft~\cite{nie2026kernelcraft} & PLENA, AMD/Coral, BOOM (4) & Bare ASM/C & Unverified docs & Live loop & Memory-diff repair \\ \trow
    Autocomp~\cite{hong2025autocomp} & Gemmini/Train./GPU (3) & Native/DSL & Unverified + menu & Valid seed & Beam search + reuse \\ \trow
    KernelEvolve~\cite{liao2025kernelevolve} & NVIDIA, AMD, MTIA (3) & Triton/TLX & Persistent KB + prof. & Live loop & Kernel tree search \\ \trow
    ModelBlaster~\cite{dong2026modelblaster} & NVIDIA, Adreno, RVV (3) & CUDA/OCL/C & AC-TGD profile KB & Live loop & Graph + kernel search \\ \trow
    Hawk~\cite{wen2026hawk} / Chen et al.~\cite{chen2026ascendevolve} & Huawei Ascend NPU (1) & Ascend C & Versioned docs & Live loop & Profiling + evolution \\ \trow
    SAGE~\cite{fan2026sage} / EvoKernel~\cite{zheng2026evokernel} & Huawei Ascend NPU (1) & Ascend C & Live utility memory & Live loop & Hot/cold mem.\ + loop \\ \trow
    KLineage~\cite{zhang2026klineage} & NVIDIA GPU, Ascend (2) & CUDA/Ascend & Deopt.\ expert skills & Live loop & Scope-cond.\ live opt. \\ \trow
    AccelOpt~\cite{zhang2026accelopt} & AWS Trainium 1/2 (1) & Vendor NKI & Slow$\to$fast memory & Valid seed & Beam search + mem. \\ \trow
    Chun~\cite{chun2026npuloop} & FuriosaAI RNGD NPU (1) & \texttt{furiosa-opt} & Verified + 141 rules$^{\ast}$ & Live loop & Design-tree search \\
    \midrule
    \multicolumn{6}{@{}l}{\emph{Compiler-mediated and DSL-bounded agent systems}} \\
    SyclKitt.~\cite{jiang2026syclkittens} / CuTeGen~\cite{saba2026cutegen} & Intel Max / NVIDIA (1 each) & SYCL / CuTe & Tile API / prof. & Live loop & Policy over tile API \\ \trow
    CAKE~\cite{ye2026cake} & NVIDIA Amp.--Blackw. (1) & Cake IR & Co-evolving IR rules & Live loop & Pre-compile IR verif. \\ \trow
    Contour~\cite{gao2026contour} & Gemmini, PLENA, VTA (3) & Map.\ knobs & RTL-lifted TAIDL & Zero-exec$^{\dagger}$ & Measured knob search \\
    \midrule
    \textbf{Alloy (this work)} & SoftHier, GH200, MI300A, Tensix (4) & Bare native & Toolchain catalog & Zero-exec & Per-prim.\ + judge \\
    \bottomrule
  \end{tabularx}
  \caption{Unlike live-loop, reinforcement-learning (RL), and compiler-mediated agents, Alloy delivers bare native code with zero target executions per kernel. $(n)$ counts evaluated hardware families. \emph{1st Valid} gives how a system obtains its first valid kernel: \emph{Live loop} (runtime execution feedback), \emph{Valid seed} (a working baseline), or \emph{Zero-exec} (no kernel execution). ASM: assembly. KB: knowledge base. NPU: neural processing unit. $^{\ast}$Chun re-verifies rules across SDK bumps. $^{\dagger}$Contour emits a verified default without executions, but its search executes.}
  \label{tab:related-compare}
\end{table*}

\subsection{Cost per Passing Kernel}
\label{sec:rq4}

Replacing raw manuals with on-demand primitive lookup yields substantial token and API savings without sacrificing speed. Across 60 SoftHier GEMM, Dual-GEMM, and Attention episodes, \texttt{alloy-lookup} cuts Kimi~K3.1's weighted token cost $C^{w}$ per passing kernel by $12.1\times$ relative to \texttt{docs-md}---driven primarily by higher pass rates alongside lower per-episode spend (median $0.16$M vs.\ $0.22$M)---while appended \texttt{alloy-docs} costs $1.82$M per passing kernel over the same 60 episodes. On GEMM and Dual-GEMM alone, \texttt{alloy-docs} costs $0.97$M per passing kernel versus $0.20$M for the same-build \texttt{alloy-lookup} control: a $4.9\times$ cost reduction at matched $\text{fast}_{0.8}$ (22/40 vs.\ 23/40). On HAB for SoftHier and Tensix, \texttt{alloy-lookup} lowers $C^{w}$ per question for every model and reduces API spend per target by 29--51\% on Claude and 33--55\% on GPT-6, whereas Sonnet~5.5's spend rises on code-abundant GH200 and MI300A (Table~\ref{tab:awareness}).

\subsection{Threats to Validity}
\label{sec:threats}

Five methodological limits bound our evaluation: (i)~\texttt{ttsim} reports no Tensix timing (restricting Tensix to functional Pass@1) and leaves 73 of 480 Tensix matrix episodes undecided; (ii)~stochastic run-to-run variance exceeds single-run Fisher intervals (Kimi~K3.1 \texttt{alloy-lookup} passed 6/20 and 15/20 SoftHier GEMM episodes across two repetitions); (iii)~HAB correlations rank model--target pairs without establishing causation, and HAB-Exec audits three contracts explicitly encoded in Alloy's catalog; (iv)~SoftHier's catalog, reference outputs, and judge share authors; and (v)~all results isolate blind synthesis rather than Alloy embedded inside an execution-feedback loop.

\section{Related Work}
\label{sec:related}

Table~\ref{tab:related-compare} contrasts agentic kernel-generation systems.

\paragraph{Coding agents, benchmarks, and context engineering.}
Prior kernel benchmarks evaluate finished code via live execution across GPUs~\cite{ouyang2025kernelbench,ma2026commbench,wen2025multikernelbench}, CPU SIMD~\cite{he2025simdbench}, PTX~\cite{zhang2026ptxbench}, NPUs and TPUs~\cite{kalade2025npueval,tschand2026jaxbench}, and emerging hardware~\cite{nie2026kernelcraft}; HAB instead diagnoses architectural readiness before synthesis without executing a kernel. Post-trained kernel models and vectorizers~\cite{vectrans,llmvectorizer,baronio2026kevin,li2026cudal1,cao2026ascendkernelgen,tang2026nkiagent} improve pass rates but incur per-target training cost. Repository-context studies~\cite{arman2026compactdocs,gloaguen2026agentsmd} show that static context files add no accuracy when the needed knowledge is already available, whereas our MI300A runs regress. Training-free agents rely on execution-driven search~\cite{novikov2025alphaevolve,wang2025geak,hong2025autocomp,liao2025kernelevolve}, persistent memory~\cite{zhang2026accelopt,wen2026hawk,chun2026npuloop}, or multi-turn repair~\cite{laban2025multiturn}; Alloy complements these loops with upfront readiness probing and execution-tested primitives.

\paragraph{Autotuning, tile DSLs, and vector math.}
Autotuners and tensor schedulers~\cite{opentuner,chen2018tvm,zheng2020ansor} search schedules, while microkernel libraries~\cite{vanzee2015blis,cutlass}, scheduling languages~\cite{ragankelley2013halide,ikarashi2022exo}, and tile DSLs~\cite{tillet2019triton,spector2024thunderkittens,wang2026tilelang} separate schedules from microkernels atop an existing compiler or vendor library. Vector math spans CPU libraries~\cite{glibc-libmvec,svml,sleef} and verified polynomial generators~\cite{sibidanov2022coremath,lim2021rlibm32,metalibm}; Alloy brings selectable-accuracy lowerings and toolchain-keyed error records to emerging accelerators without a compiler backend.

\paragraph{Compiler backends and verification.}
Lifting and typed-IR frameworks~\cite{gao2026contour,jain2025taidl,jain2026act,gao2026tensorlift,ye2026cake,chandran2026teal,veit2026kernelcontracts} expose compiler-derived mapping surfaces or cross-silicon contracts, whereas downstream verifiers~\cite{betts2012gpuverify,yang2026tensorrace,wu2026sentryward,an2026accelsync} check finished kernels post-synthesis. Alloy requires no compiler backend: upstream ISA lifters can populate its catalog, and downstream verifiers remain orthogonal whole-kernel checks.

\section{Conclusion}
\label{sec:conclusion}

Retargeting coding agents to emerging accelerators should require specifying tested hardware primitives, not retraining models or building compiler backends. Using 17 execution-free questions, HAB diagnoses readiness upfront: unassisted HAB-Recall tracks blind matrix Pass@1 ($\rho = 0.62$) and flags saturated GPU regimes where extra documentation adds nothing, while HAB-Exec exposes that raw vendor manuals leave execution-only runtime contracts at 0\% across all eight tested models.

Supplying those verified contracts through Alloy lifts Kimi~K3.1's $\text{fast}_{0.8}$ on SoftHier GEMM and Dual-GEMM from 5\% to 55\% and raises Qwen3.8~27B Pass@1 from 25\% to 75\% (with \texttt{alloy-docs}). Verified content -- not tool ceremony -- drives this leap: appended static primitives match interactive lookup in speed, whereas lookup replaces raw manuals and cuts Kimi~K3.1's weighted token cost per passing kernel by $4.9\times$ over \texttt{alloy-docs} on matrix kernels ($12.1\times$ over \texttt{docs-md} on SoftHier matrix and Attention kernels). Hardware primitives enable optimization without replacing it: catalogs must capture inter-call state transitions (such as Tensix unpacker switches), and complex schedules such as Attention mark where verified primitives should pair with live search.

\section*{Acknowledgements}
This work was supported by the Horizon Europe project DGPT, grant number 101334478. We thank the Swiss National Supercomputing Centre (CSCS) for supporting this work (project g34).

%% file: figures/public_code.tex
\begin{tikzpicture}
  \begin{axis}[figaxis, width=0.86\columnwidth, height=3.6cm, ymode=log, ymin=0.5, ymax=2e5, xmin=-1.0, xmax=10.6,
      ytick={1,10,100,1000,10000,100000}, minor ytick={0.5,2,5,20,50,200,500,2000,5000,2e+04,5e+04,2e+05},
      xtick={0,1,2,3,4,5,6,7,8,9,10}, xticklabels={Neon,AVX2,AVX-512,Blackwell,Hopper,CDNA,RVV,SVE,Tensix,SME,SoftHier}, x tick label style={rotate=90, anchor=east},
      ylabel={Count on GitHub}, legend cell align=left,
      legend style={at={(0.02,0.03)}, anchor=south west, draw=black!25}]
    \addplot[only marks, mark=*, mark size=2pt, color={rgb,255:red,197;green,176;blue,213}, forget plot] coordinates {(0,52494)};
    \addplot[only marks, mark=*, mark size=2pt, color={rgb,255:red,174;green,199;blue,232}, forget plot] coordinates {(1,47298)};
    \addplot[only marks, mark=*, mark size=2pt, color={rgb,255:red,31;green,119;blue,180}, forget plot] coordinates {(2,29616)};
    \addplot[only marks, mark=*, mark size=2pt, color={rgb,255:red,140;green,86;blue,75}, forget plot] coordinates {(6,2501)};
    \addplot[only marks, mark=*, mark size=2pt, color={rgb,255:red,148;green,103;blue,189}, forget plot] coordinates {(7,2282)};
    \addplot[only marks, mark=diamond*, mark size=2.6pt, color={rgb,255:red,179;green,88;blue,6}, forget plot] coordinates {(3,16002)};
    \addplot[only marks, mark=diamond*, mark size=2.6pt, color={rgb,255:red,255;green,127;blue,14}, forget plot] coordinates {(4,6921)};
    \addplot[only marks, mark=diamond*, mark size=2.6pt, color={rgb,255:red,44;green,160;blue,44}, forget plot] coordinates {(5,3314)};
    \addplot[only marks, mark=diamond*, mark size=2.6pt, color={rgb,255:red,214;green,39;blue,40}, forget plot] coordinates {(8,1321)};
    \addplot[only marks, mark=diamond*, mark size=2.6pt, color={rgb,255:red,91;green,58;blue,140}, forget plot] coordinates {(9,728)};
    \addplot[only marks, mark=diamond*, mark size=2.6pt, color={rgb,255:red,227;green,119;blue,194}, forget plot] coordinates {(10,23)};
    \node[anchor=south, inner sep=2.8pt, xshift=-3pt, yshift=0pt, font=\sffamily\fignote, text=figink] at (axis cs:0,52494) {52.5k};
    \node[anchor=south, inner sep=2.8pt, xshift=0pt, yshift=7pt, font=\sffamily\fignote, text=figink] at (axis cs:1,47298) {47.3k};
    \node[anchor=south, inner sep=2.8pt, xshift=0pt, yshift=7pt, font=\sffamily\fignote, text=figink] at (axis cs:2,29616) {29.6k};
    \node[anchor=south, inner sep=2.8pt, xshift=3pt, yshift=0pt, font=\sffamily\fignote, text=figink] at (axis cs:3,16002) {16.0k};
    \node[anchor=south, inner sep=2.8pt, xshift=0pt, yshift=0pt, font=\sffamily\fignote, text=figink] at (axis cs:4,6921) {6.9k};
    \node[anchor=south, inner sep=2.8pt, xshift=-3pt, yshift=0pt, font=\sffamily\fignote, text=figink] at (axis cs:5,3314) {3.3k};
    \node[anchor=south, inner sep=2.8pt, xshift=0pt, yshift=7pt, font=\sffamily\fignote, text=figink] at (axis cs:6,2501) {2.5k};
    \node[anchor=south, inner sep=2.8pt, xshift=0pt, yshift=7pt, font=\sffamily\fignote, text=figink] at (axis cs:7,2282) {2.3k};
    \node[anchor=south, inner sep=2.8pt, xshift=0pt, yshift=7pt, font=\sffamily\fignote, text=figink] at (axis cs:8,1321) {1.3k};
    \node[anchor=south, inner sep=2.8pt, xshift=3pt, yshift=0pt, font=\sffamily\fignote, text=figink] at (axis cs:9,728) {728};
    \node[anchor=south, inner sep=2.8pt, xshift=0pt, yshift=0pt, font=\sffamily\fignote, text=figink] at (axis cs:10,23) {23};
    \addplot[only marks, mark=square*, mark size=1.8pt, color={rgb,255:red,197;green,176;blue,213}, forget plot] coordinates {(0,20129)};
    \addplot[only marks, mark=square*, mark size=1.8pt, color={rgb,255:red,174;green,199;blue,232}, forget plot] coordinates {(1,21869)};
    \addplot[only marks, mark=square*, mark size=1.8pt, color={rgb,255:red,31;green,119;blue,180}, forget plot] coordinates {(2,10727)};
    \addplot[only marks, mark=square*, mark size=1.8pt, color={rgb,255:red,179;green,88;blue,6}, forget plot] coordinates {(3,1430)};
    \addplot[only marks, mark=square*, mark size=1.8pt, color={rgb,255:red,255;green,127;blue,14}, forget plot] coordinates {(4,1139)};
    \addplot[only marks, mark=square*, mark size=1.8pt, color={rgb,255:red,44;green,160;blue,44}, forget plot] coordinates {(5,1405)};
    \addplot[only marks, mark=square*, mark size=1.8pt, color={rgb,255:red,140;green,86;blue,75}, forget plot] coordinates {(6,884)};
    \addplot[only marks, mark=square*, mark size=1.8pt, color={rgb,255:red,148;green,103;blue,189}, forget plot] coordinates {(7,1246)};
    \addplot[only marks, mark=square*, mark size=1.8pt, color={rgb,255:red,214;green,39;blue,40}, forget plot] coordinates {(8,165)};
    \addplot[only marks, mark=square*, mark size=1.8pt, color={rgb,255:red,91;green,58;blue,140}, forget plot] coordinates {(9,248)};
    \addplot[only marks, mark=square*, mark size=1.8pt, color={rgb,255:red,227;green,119;blue,194}, forget plot] coordinates {(10,3)};
    \node[anchor=north, inner sep=2.8pt, xshift=-3pt, yshift=0pt, font=\sffamily\fignote, text=figink] at (axis cs:0,20129) {20.1k};
    \node[anchor=north, inner sep=2.8pt, xshift=3pt, yshift=0pt, font=\sffamily\fignote, text=figink] at (axis cs:1,21869) {21.9k};
    \node[anchor=north, inner sep=2.8pt, xshift=0pt, yshift=0pt, font=\sffamily\fignote, text=figink] at (axis cs:2,10727) {10.7k};
    \node[anchor=north, inner sep=2.8pt, xshift=-3pt, yshift=0pt, font=\sffamily\fignote, text=figink] at (axis cs:3,1430) {1.4k};
    \node[anchor=north, inner sep=2.8pt, xshift=0pt, yshift=-7pt, font=\sffamily\fignote, text=figink] at (axis cs:4,1139) {1.1k};
    \node[anchor=north, inner sep=2.8pt, xshift=0pt, yshift=-7pt, font=\sffamily\fignote, text=figink] at (axis cs:5,1405) {1.4k};
    \node[anchor=north, inner sep=2.8pt, xshift=0pt, yshift=-7pt, font=\sffamily\fignote, text=figink] at (axis cs:6,884) {884};
    \node[anchor=north, inner sep=2.8pt, xshift=3pt, yshift=0pt, font=\sffamily\fignote, text=figink] at (axis cs:7,1246) {1.2k};
    \node[anchor=north, inner sep=2.8pt, xshift=-3pt, yshift=0pt, font=\sffamily\fignote, text=figink] at (axis cs:8,165) {165};
    \node[anchor=north, inner sep=2.8pt, xshift=3pt, yshift=0pt, font=\sffamily\fignote, text=figink] at (axis cs:9,248) {248};
    \node[anchor=north, inner sep=2.8pt, xshift=0pt, yshift=0pt, font=\sffamily\fignote, text=figink] at (axis cs:10,3) {3};
    \addlegendimage{only marks, mark=*, mark size=2pt, figink}
    \addlegendentry{Vector-FMA Files}
    \addlegendimage{only marks, mark=diamond*, mark size=2.6pt, figink}
    \addlegendentry{Matrix-Instruction Files}
    \addlegendimage{only marks, mark=square*, mark size=1.8pt, figink}
    \addlegendentry{Projects (Forks and Copies Once)}
  \end{axis}
\end{tikzpicture}

%% file: figures/alloy_overview.tex
\begin{tikzpicture}
  \pgfmathsetlengthmacro{\u}{\columnwidth/600}
  \tikzset{
    ttl/.style={font=\fighead\figsans, anchor=north},
    sub/.style={font=\fignote\figsans, text=figmuted, anchor=north},
    chip/.style={figbox, draw=figmuted, fill=white, line width=0.55pt, minimum width=104*\u, minimum height=34*\u,
      font=\fignote\figsans, text=figink, align=center},
    branch/.style={figbox, minimum width=286*\u, minimum height=118*\u, anchor=north west},
    arr/.style={figarrow, line width=1pt}}

  \node[figbox, draw=figblue!75, line width=1pt, fill=figbluebg, minimum width=600*\u, minimum height=114*\u, anchor=north west] (cat) at (0,0) {};
  \node[ttl, text=figink] at ($(cat.north)+(0,-5*\u)$) {\textbf{Alloy}: Catalog of Tested Primitives};
  \node[sub] at ($(cat.north)+(0,-31*\u)$) {Keyed by Target, SDK, Compiler, and Flags};
  \node[chip, minimum width=116*\u, anchor=north west] (c0) at ($(cat.north west)+(18*\u,-62*\u)$) {Vector ISAs};
  \node[chip, right=8*\u of c0] (c1) {Hopper};
  \node[chip, right=8*\u of c1] (c2) {CDNA2/3};
  \node[chip, right=8*\u of c2] (c3) {Tensix};
  \node[chip, right=8*\u of c3] (c4) {SoftHier};

  \node[branch, draw=cfgadocsedge, line width=0.9pt, fill=cfgadocsfill!55!white] (static) at (0,-156*\u) {};
  \node[ttl, text=cfgadocsedge] at ($(static.north)+(0,-6*\u)$) {\textbf{\figcode{alloy-docs}} (Static)};
  \node[font=\fignote\figsans, text=figink, align=center, anchor=north] at ($(static.north)+(0,-34*\u)$)
    {Markdown catalog page,\\[-1pt]read via docs tools};

  \node[branch, draw=figblue!75, line width=0.9pt, fill=white] (tool) at (314*\u,-156*\u) {};
  \node[ttl, text=figbluedark] at ($(tool.north)+(0,-6*\u)$) {\textbf{\figcode{alloy-lookup}} (Interactive)};
  \node[font=\fignote\figsans, text=figink, align=center, anchor=north] at ($(tool.north)+(0,-34*\u)$)
    {One query per primitive:\\[-1pt]tested code or a rejection};

  \draw[arr, draw=figink] (143*\u,-114*\u) -- (static.north)
    node[midway, right=3pt, font=\fignote\figsans, text=cfgadocsedge] {Export Static};
  \draw[arr, draw=figink] (457*\u,-114*\u) -- (tool.north)
    node[midway, left=3pt, font=\fignote\figsans, text=figbluedark] {Serve Tool};

  \node[figbox, draw=figmuted, fill=white, minimum width=600*\u, minimum height=66*\u, anchor=north west] (agent) at (0,-318*\u) {};
  \node[ttl, text=figink] at ($(agent.north)+(0,-6*\u)$) {\textbf{Coding Agent}: Native Kernel Source};
  \node[sub] at ($(agent.north)+(0,-33*\u)$) {C / CUDA / HIP / Metalium $\cdot$ Owns Tiling and Fusion};
  \draw[arr, draw=figink] (static.south) -- (143*\u,-318*\u)
    node[midway, right=3pt, font=\fignote\figsans, text=figgreendark] {Read as Text};
  \draw[arr, draw=figink, {Stealth[length=4.5pt,width=4.5pt]}-{Stealth[length=4.5pt,width=4.5pt]}] (tool.south) -- (457*\u,-318*\u)
    node[midway, left=3pt, font=\fignote\figsans, text=figbluedark] {Query / Reply};

  \node[figbox, draw=figmuted, fill=figsurface, minimum width=600*\u, minimum height=58*\u, anchor=north west] (judge) at (0,-422*\u) {};
  \draw[arr, draw=figink] (agent.south) -- (judge.north)
    node[midway, right=4pt, font=\fignote\figsans, text=figink] {Submit Native Source};
  \node[ttl, text=figink] at ($(judge.north)+(0,-5*\u)$) {\textbf{External Judge}: Correctness \& Speed};
  \node[sub] at ($(judge.north)+(0,-29*\u)$) {Hidden Inputs $\cdot$ Whole Kernel $\cdot$ After Synthesis};
\end{tikzpicture}

%% file: figures/hardware_model.tex
\begin{tikzpicture}[
    font=\figsans\figtext, text=figink,
    title/.style={font=\figsans\fighead\bfseries},
    sub/.style={font=\figsans\fignote, text=figmuted},
    box/.style={figbox, line width=0.9pt, anchor=north west},
    move/.style={-{Stealth[length=5.5pt, width=5.5pt]}, line width=1.15pt, figblue},
  ]
  \def\W{8.4}  

  \node[box, draw=figblue!65, fill=figbluebg!35!white, minimum width=\W cm, minimum height=4.94cm] (schema) at (0, 0) {};
  \node[title, text=figbluedark, anchor=north west] at (0.14, -0.07) {Alloy's Four-Role Abstract Machine};

  \node[box, draw=figteal, fill=white, minimum width=1.45cm, minimum height=1.20cm] (glob) at (0.16, -0.60) {};
  \node[font=\figsans\figtext\bfseries, text=figtealdark, anchor=north] at ([yshift=-0.10cm]glob.north) {\figcode{global}};
  \node[sub, anchor=south] at ([yshift=0.14cm]glob.south) {Off-Chip};

  \node[box, draw=figteal, fill=white, minimum width=2.95cm, minimum height=1.20cm] (shr) at (2.56, -0.60) {};
  \node[font=\figsans\figtext\bfseries, text=figtealdark, anchor=north] at ([yshift=-0.06cm]shr.north) {\figcode{shared} (per PE)};
  \node[figbox, draw=figorange, fill=figorangebg, line width=0.55pt, minimum width=2.75cm, minimum height=0.38cm,
        font=\figsans\fignote, text=figorangedark, anchor=south] at ([yshift=0.11cm]shr.south) {\figcode{\bfseries limits}: Byte Budget};

  \node[box, draw=figteal, fill=white, dashed, minimum width=1.75cm, minimum height=1.20cm] (rem) at (6.46, -0.60) {};
  \node[font=\figsans\figtext\bfseries, text=figtealdark, anchor=north] at ([yshift=-0.10cm]rem.north) {\figcode{remote}};
  \node[sub, anchor=south] at ([yshift=0.14cm]rem.south) {Other PEs};

  \draw[move, {Stealth[length=5pt, width=5pt]}-{Stealth[length=5pt, width=5pt]}] (glob.east) -- (shr.west)
    node[midway, above=2pt, font=\figsans\fignote\bfseries, text=figbluedark] {\figcode{copy}};
  \draw[move, {Stealth[length=5pt, width=5pt]}-{Stealth[length=5pt, width=5pt]}] (shr.east) -- (rem.west)
    node[midway, above=2pt, font=\figsans\fignote\bfseries, text=figbluedark] {NoC};

  \node[box, draw=figmuted, fill=figsurface, minimum width=8.08cm, minimum height=1.58cm] (pe) at (0.16, -2.20) {};
  \node[font=\figsans\fignote\bfseries, text=figmuted, anchor=north west] at (0.26, -2.23) {Compute \& Sync (per PE)};
  \draw[move, {Stealth[length=5pt, width=5pt]}-{Stealth[length=5pt, width=5pt]}] (shr.south) -- (shr.south |- pe.north)
    node[midway, right=3pt, font=\figsans\fignote\bfseries, text=figbluedark] {\figcode{copy}};

  \node[box, draw=figmuted, fill=white, minimum width=2.56cm, minimum height=0.95cm] (vec) at (0.28, -2.72) {};
  \node[font=\figsans\figtext\bfseries, anchor=north] at ([yshift=-0.07cm]vec.north) {Vector \& Math};
  \node[sub, anchor=south] at ([yshift=0.07cm]vec.south) {SIMD, ULP Tiers};

  \node[box, draw=figmuted, fill=white, minimum width=2.44cm, minimum height=0.95cm] (mat) at (2.98, -2.72) {};
  \node[font=\figsans\figtext\bfseries, anchor=north] at ([yshift=-0.07cm]mat.north) {Matrix (\figcode{mma})};
  \node[sub, anchor=south] at ([yshift=0.07cm]mat.south) {Tile Products};

  \node[box, draw=figgreen, fill=figgreenbg, minimum width=2.56cm, minimum height=0.95cm] (sync) at (5.56, -2.72) {};
  \node[font=\figsans\figtext\bfseries, text=figgreendark, anchor=north] at ([yshift=-0.07cm]sync.north) {Async Sync};
  \node[font=\figsans\fignote, text=figgreendark, anchor=south] at ([yshift=0.07cm]sync.south) {\figcode{wait} on Handle};

  \node[figbox, draw=figblue!60, fill=white, line width=0.6pt, minimum width=8.08cm, text width=7.84cm,
        align=center, minimum height=0.94cm, font=\figsans\fignote, text=figink, anchor=north west] at (0.16, -3.90)
    {\textbf{Entry Output:} Tested native code + waits, legal-shape rejections, and toolchain-keyed error record};

  \node[box, draw=figink, dashed, fill=figsurface, minimum width=\W cm, minimum height=1.30cm] (agent) at (0, -5.04) {};
  \node[font=\figsans\figtext\bfseries, text=figink, anchor=north west] at (0.18, -5.15)
    {Left to the Agent (No New IR or Compiler Backend)};
  \node[sub, text width=8.0cm, align=left, anchor=north west] at (0.18, -5.54)
    {Whole-kernel tiling, double buffering, fusion, loop nests, and barrier phases};
\end{tikzpicture}

%% file: figures/ask_mapping.tex
\providecommand{\askop}[1]{\textcolor{figbluedark}{\textbf{#1}}}
\providecommand{\asksrc}[1]{\textcolor{figteal}{\textbf{#1}}}
\providecommand{\askdst}[1]{\textcolor{figteal}{\textbf{#1}}}
\providecommand{\askhdl}[1]{\textcolor{figgreendark}{\textbf{#1}}}
\providecommand{\askty}[1]{\textcolor{figmuted}{\textbf{#1}}}
\providecommand{\asksh}[1]{\textcolor{figshape}{\textbf{#1}}}
\providecommand{\asklay}[1]{\textcolor{figpurpledark}{\textbf{#1}}}
\begin{tikzpicture}[x=1pt, y=1pt,
    code/.style={font=\ttfamily\figcodesize, text=codetxt, anchor=base west, inner sep=0pt},
    num/.style={font=\figsans\fignote, text=codeln, anchor=base east, inner sep=0pt},
    lab/.style={font=\figsans\fignote, text=codeln, anchor=base east, inner sep=0pt},
    hdr/.style={font=\figsans\fighead\bfseries, text=codetxt, anchor=base west, inner sep=0pt},
    tag/.style={font=\figsans\fignote, text=tagtxt, fill=tagbg, anchor=base east,
      inner xsep=2pt, inner ysep=1.6pt},
    flowlab/.style={font=\figsans\fignote, text=figmuted, anchor=west, inner sep=0pt}]
  \pgfmathsetmacro{\W}{\columnwidth/1pt}
  \colorlet{askissuebg}{figbluebg!60!white}
  \colorlet{askwaitbg}{figgreenbg!45!white}
  \newcommand{\askrow}[6]{%
    \fill[#2] (1.2, #1) rectangle (\W-1.2, #1-9.4);
    \fill[#3] (2.4, #1-0.7) rectangle (4.4, #1-8.7);
    \node[num] at (13.5, #1-6.6) {#4};
    \node[code] at (16.5, #1-6.6) {#5};
    \node[lab] at (\W-4, #1-6.6) {#6};}
  \newcommand{\askpanel}[4]{%
    \node[hdr] at (0, #1) {#2};
    \node[tag] at (\W, #1) {#3};
    \draw[black!22, line width=0.4pt] (0, #1-4) rectangle (\W, #1-5.2-#4*9.9-0.7);}
  \newcommand{\askflow}[3]{%
    \draw[figarrow, figgray] (\W/2-40, #1) -- (\W/2-40, #2);
    \node[flowlab] at (\W/2-35, #1/2+#2/2) {#3};}

  \askpanel{-7}{(a) Ask Query}{\asksrc{Space}\,:\,\askty{Type}\,:\,\asksh{Shape}\,:\,\asklay{Layout}}{3}
  \askrow{-12.2}{askissuebg}{figblue}{1}{ask sm90 \askop{copy} \asksrc{-{}-src global}:\askty{f16}:\asksh{64x64}}{}
  \askrow{-22.1}{askissuebg}{figblue}{}{\phantom{ask sm90 copy }\askdst{-{}-dst shared}:\askty{f16}:\asksh{64x64}:\asklay{row\_major:b128}}{}
  \askrow{-32.0}{askwaitbg}{figgreen}{2}{ask sm90 \askhdl{wait} \askhdl{-{}-on mbarrier}}{}
  \askflow{-44.6}{-55.6}{Alloy Binds the Operands}

  \askpanel{-64.6}{(b) Abstract Instruction}{Copy Returns a Handle}{4}
  \askrow{-69.8}{askissuebg}{figblue}{1}{\askhdl{sync} $\leftarrow$ \askop{copy} \asksrc{X}, \askdst{Y}}{Issue}
  \askrow{-79.7}{askissuebg}{figblue}{}{\ \ \asksrc{X}: \asksrc{global} \askty{f16}[\asksh{64$\times$64}]}{Source}
  \askrow{-89.6}{askissuebg}{figblue}{}{\ \ \askdst{Y}: \askdst{shared} \askty{f16}[\asksh{64$\times$64}] \asklay{row\_major b128}}{Destination}
  \askrow{-99.5}{askwaitbg}{figgreen}{2}{\askhdl{wait} \askhdl{sync}}{Wait on the Handle}
  \askflow{-112.1}{-123.1}{Alloy Returns the Tested Hopper Code}

  \askpanel{-132.1}{(c) NVIDIA Hopper (\texttt{sm\_90a}, PTX)}{TMA + \texttt{mbarrier}}{3}
  \askrow{-137.3}{askissuebg}{figblue}{1}{mbarrier.arrive.expect\_tx \_, \askhdl{[bar]}, \asksh{8192};}{\asksh{64$\times$64}\,$\times$\,\askty{2}\,Bytes}
  \askrow{-147.2}{askissuebg}{figblue}{1}{\askop{cp.async.bulk.tensor.2d} \askdst{[Y]}, \asksrc{[tmX,\{j,i\}]}, \askhdl{[bar]};}{Issue}
  \askrow{-157.1}{askwaitbg}{figgreen}{2}{L: \askhdl{mbarrier.try\_wait.parity} p,\askhdl{[bar]},ph; @!p bra L;}{Wait}
\end{tikzpicture}

%% file: references.bib
@manual{riscv-vector,
  title = {{RISC-V ``V'' Vector Extension, Version 1.0}},
  author = {{RISC-V International}},
  year = {2021},
  url = {https://github.com/riscvarchive/riscv-v-spec},
  note = {Version 1.0 (tag v1.0). Accessed: 2025-12-04}
}

@misc{vectrans,
  author = {Zheng, Zhongchun and Wu, Kan and Cheng, Long and Li, Lu and Rocha, Rodrigo C. O. and Liu, Tianyi and Wei, Wei and Zeng, Jianjiang and Zhang, Xianwei and Gao, Yaoqing},
  title = {{VecTrans: Enhancing Compiler Auto-Vectorization through LLM-Assisted Code Transformations}},
  year = {2025},
  eprint = {2503.19449},
  archivePrefix = {arXiv},
  primaryClass = {cs.SE},
  doi = {10.48550/arXiv.2503.19449}
}

@manual{intel-isa,
  title = {{Intel\textregistered\ 64 and IA-32 Architectures Software Developer's Manual, Combined Volumes}},
  author = {{Intel Corporation}},
  year = {2025},
  note = {Order No. 325462},
  url = {https://www.intel.com/content/www/us/en/developer/articles/technical/intel-sdm.html}
}

@manual{intel-avx512fp16,
  title = {{Intel\textregistered\ AVX512-FP16 Architecture Specification}},
  author = {{Intel Corporation}},
  year = {2021},
  note = {Document 347407-001, Revision 1.0},
  url = {https://www.intel.com/content/www/us/en/content-details/678970/intel-avx512-fp16-architecture-specification.html}
}

@online{arm-neon,
  author = {{Arm Limited}},
  title = {{Arm Neon Intrinsics Reference (Advanced SIMD)}},
  year = {2025},
  organization = {Arm Software},
  url = {https://arm-software.github.io/acle/neon_intrinsics/advsimd.html},
  urldate = {2025-12-06},
  note = {Part of the Arm C Language Extensions (ACLE) specification}
}

@misc{softhier,
  author = {{PULP Platform (ETH Zurich and University of Bologna)}},
  title = {{SoftHier SDK}},
  year = {2026},
  howpublished = {GitHub repository},
  url = {https://github.com/pulp-platform/softhier-sdk},
  note = {Simulation model in the GVSoC \texttt{soft\_hier\_release} branch. Accessed: 2026-12-03}
}

@article{sleef,
  author = {Shibata, Naoki and Petrogalli, Francesco},
  journal = {IEEE Transactions on Parallel and Distributed Systems},
  title = {{SLEEF: A Portable Vectorized Library of C Standard Mathematical Functions}},
  year = {2020},
  volume = {31},
  number = {6},
  pages = {1316--1327},
  doi = {10.1109/TPDS.2019.2960333}
}

@online{glibc-libmvec,
  title = {{libmvec: Vector Math Library in the GNU C Library}},
  author = {{GNU Project}},
  year = {2015},
  url = {https://sourceware.org/glibc/wiki/libmvec},
  note = {Accessed: 2026-11-28}
}

@online{svml,
  title = {{fimf-use-svml, Qimf-use-svml}},
  author = {{Intel Corporation}},
  year = {2026},
  url = {https://www.intel.com/content/www/us/en/docs/dpcpp-cpp-compiler/developer-guide-reference/2026-2/fimf-use-svml-qimf-use-svml.html},
  note = {Intel oneAPI DPC++/C++ Compiler Developer Guide and Reference. Accessed: 2026-11-28}
}

@inproceedings{llmvectorizer,
  author = {Taneja, Jubi and Laird, Avery and Yan, Cong and Musuvathi, Madan and Lahiri, Shuvendu K.},
  title = {{LLM-Vectorizer: LLM-Based Verified Loop Vectorizer}},
  booktitle = {Proceedings of the 23rd ACM/IEEE International Symposium on Code Generation and Optimization (CGO)},
  publisher = {ACM},
  year = {2025},
  pages = {137--149},
  doi = {10.1145/3696443.3708929},
  address = {New York, NY, USA}
}

@inproceedings{opentuner,
  series = {PACT '14},
  title = {{OpenTuner: An Extensible Framework for Program Autotuning}},
  url = {http://dx.doi.org/10.1145/2628071.2628092},
  DOI = {10.1145/2628071.2628092},
  booktitle = {Proceedings of the 23rd International Conference on Parallel Architectures and Compilation},
  publisher = {ACM},
  author = {Ansel, Jason and Kamil, Shoaib and Veeramachaneni, Kalyan and Ragan-Kelley, Jonathan and Bosboom, Jeffrey and O'Reilly, Una-May and Amarasinghe, Saman},
  year = {2014},
  month = Aug,
  pages = {303--316},
  collection = {PACT '14},
  address = {New York, NY, USA}
}

@misc{hpcagentbench,
  author = {Budanaz, Yakup Koray and Paleari, Lorenzo and Copik, Marcin and Calotoiu, Alexandru and Schneider, Timo and Choong, Benjamin Chen Ming and Chandran, Shriram and Hulsbergen, Lars and Widmer, Levi and Hoefler, Torsten},
  title = {{HPCAgent-Bench}: A Framework for Sound Benchmarking of Code-Optimizing Agents, Harnesses, and Skills},
  year = {2026},
  eprint = {2610.20673},
  archivePrefix = {arXiv},
  primaryClass = {cs.SE},
  doi = {10.48550/arXiv.2610.20673}
}

@inproceedings{metalibm,
  author = {Kupriianova, Olga and Lauter, Christoph},
  title = {{Metalibm: A Mathematical Functions Code Generator}},
  booktitle = {Mathematical Software -- ICMS 2014},
  publisher = {Springer Berlin Heidelberg},
  year = {2014},
  pages = {713--717},
  doi = {10.1007/978-3-662-44199-2_106},
  address = {Berlin, Heidelberg}
}

@inproceedings{hoefler2015benchmarking,
  author = {Hoefler, Torsten and Belli, Roberto},
  title = {{Scientific Benchmarking of Parallel Computing Systems: Twelve ways to tell the masses when reporting performance results}},
  booktitle = {Proceedings of the International Conference for High Performance Computing, Networking, Storage and Analysis (SC)},
  publisher = {ACM},
  year = {2015},
  month = nov,
  pages = {1--12},
  doi = {10.1145/2807591.2807644},
  address = {New York, NY, USA}
}

@misc{gao2026contour,
  title = {{Contour: Extensible Mapping Surfaces for Agentic Accelerator Kernel Generation}},
  author = {Gao, Ruijie and Yang, Jirong and Hong, Mengtian and Lu, Youyou and Lyu, Barry and Jin, Haoran and Bleier, Nathan},
  year = {2026},
  eprint = {2608.00894},
  archivePrefix = {arXiv},
  primaryClass = {cs.AR},
  doi = {10.48550/arXiv.2608.00894}
}

@inproceedings{nie2026kernelcraft,
  author = {Nie, Jiayi and Wu, Haoran and Lai, Yao and Cao, Zeyu and Zhang, Cheng and Lou, Binglei and Wang, Erwei and Cheng, Jianyi and Jones, Timothy M. and Mullins, Robert D. and Antonova, Rika and Zhao, Yiren},
  title = {{KernelCraft: Benchmarking for Agentic Close-to-Metal Kernel Generation on Emerging Hardware}},
  booktitle = {Proceedings of the 43rd International Conference on Machine Learning},
  editor = {Zhang, Tong and Dudik, Miroslav and Jaggi, Martin and Agarwal, Alekh and Li, Sharon and Schuurmans, Dale and Zhu, Jerry and Berkenkamp, Felix and Dong, Hanze and Bietti, Alberto},
  series = {Proceedings of Machine Learning Research},
  volume = {306},
  year = {2026},
  month = jul,
  publisher = {PMLR},
  address = {Seoul, South Korea},
  pages = {93070--93121},
  url = {https://proceedings.mlr.press/v306/nie26c.html}
}

@misc{he2025simdbench,
  title = {{SimdBench: Benchmarking Large Language Models for SIMD-Intrinsic Code Generation}},
  author = {He, Yibo and Zhao, Shuoran and Huang, Jiaming and Fu, Yingjie and Yu, Hao and Huang, Cunjian and Xie, Tao},
  year = {2025},
  eprint = {2507.15224},
  archivePrefix = {arXiv},
  primaryClass = {cs.SE},
  doi = {10.48550/arXiv.2507.15224}
}

@misc{ma2026commbench,
  title = {{CommBench: Can LLMs Write Correct and Efficient GPU Communication Code?}},
  author = {Ma, Shuang and Li, Yuyi and Zhang, Yihan and Xie, Hezhi and Chen, Danyang and Ji, Shuyang and Mao, Ziming and Ji, Cheng and Prashanth, Ansha and Yang, Wenting and Wang, Yiran and Cui, Chihan and Lin, Pei Yu and Stoica, Ion and Zhou, Yang},
  year = {2026},
  eprint = {2608.04450},
  archivePrefix = {arXiv},
  primaryClass = {cs.DC},
  doi = {10.48550/arXiv.2608.04450}
}

@inproceedings{ouyang2025kernelbench,
  author = {Ouyang, Anne and Guo, Simon and Arora, Simran and Zhang, Alex L. and Hu, William and R{\'e}, Christopher and Mirhoseini, Azalia},
  title = {{KernelBench: Can LLMs Write Efficient GPU Kernels?}},
  booktitle = {Proceedings of the 42nd International Conference on Machine Learning},
  editor = {Singh, Aarti and Fazel, Maryam and Hsu, Daniel and Lacoste-Julien, Simon and Berkenkamp, Felix and Maharaj, Tegan and Wagstaff, Kiri and Zhu, Jerry},
  series = {Proceedings of Machine Learning Research},
  volume = {267},
  pages = {47356--47415},
  year = {2025},
  month = jul,
  publisher = {PMLR},
  address = {Vancouver, Canada},
  url = {https://proceedings.mlr.press/v267/ouyang25a.html}
}

@inproceedings{mytkowicz2009producing,
  author = {Mytkowicz, Todd and Diwan, Amer and Hauswirth, Matthias and Sweeney, Peter F.},
  title = {{Producing Wrong Data Without Doing Anything Obviously Wrong!}},
  booktitle = {Proceedings of the 14th International Conference on Architectural Support for Programming Languages and Operating Systems (ASPLOS)},
  publisher = {ACM},
  address = {New York, NY, USA},
  year = {2009},
  pages = {265--276},
  doi = {10.1145/1508244.1508275}
}

@misc{wang2025geak,
  title = {{Geak: Introducing Triton Kernel AI Agent \& Evaluation Benchmarks}},
  author = {Wang, Jianghui and Joshi, Vinay and Majumder, Saptarshi and Chao, Xu and Ding, Bin and Liu, Ziqiong and Brahma, Pratik Prabhanjan and Li, Dong and Liu, Zicheng and Barsoum, Emad},
  year = {2025},
  eprint = {2507.23194},
  archivePrefix = {arXiv},
  primaryClass = {cs.CL},
  doi = {10.48550/arXiv.2507.23194}
}

@inproceedings{baronio2026kevin,
  author = {Baronio, Carlo and Marsella, Pietro and Pan, Ben and Guo, Simon and Alberti, Silas},
  title = {{Kevin: Multi-Turn RL for Generating CUDA Kernels}},
  booktitle = {International Conference on Learning Representations (ICLR)},
  editor = {Vondrick, C. and Hariharan, B. and Raffel, C. and Pinto, L. and Yang, D. and Faust, A.},
  volume = {2026},
  year = {2026},
  publisher = {OpenReview.net},
  address = {Rio de Janeiro, Brazil},
  pages = {83418--83452},
  url = {https://proceedings.iclr.cc/paper_files/paper/2026/hash/86ba836d4c5dd859d795a172911745e2-Abstract-Conference.html}
}

@inproceedings{li2026cudal1,
  author = {Li, Xiaoya and Sun, Xiaofei and Wang, Albert and Li, Jiwei and Shum, Chris},
  title = {{CUDA-L1: Improving CUDA Optimization via Contrastive Reinforcement Learning}},
  booktitle = {International Conference on Learning Representations (ICLR)},
  editor = {Vondrick, C. and Hariharan, B. and Raffel, C. and Pinto, L. and Yang, D. and Faust, A.},
  volume = {2026},
  year = {2026},
  publisher = {OpenReview.net},
  address = {Rio de Janeiro, Brazil},
  pages = {123922--123957},
  url = {https://proceedings.iclr.cc/paper_files/paper/2026/hash/c94bbbef466ab1b2cfa100e41413b3a8-Abstract-Conference.html}
}

@inproceedings{cao2026ascendkernelgen,
  author = {Cao, Xinzi and Zhai, Jianyang and Li, Pengfei and Hu, Zhiheng and Yan, Cen and Mu, Bingxu and Fang, Guanghuan and She, Bin and Li, Jiayu and Su, Yihan and Tao, Dongyang and Yang, Feidiao and Wang, Chang-Dong and Lu, Yutong and Xue, Weicheng and Zhou, Bin and Tian, Yonghong},
  title = {{AscendKernelGen: LLM-Driven Kernel Generation for NPUs}},
  booktitle = {Findings of the Association for Computational Linguistics: ACL 2026},
  month = jul,
  year = {2026},
  address = {San Diego, California, USA},
  publisher = {Association for Computational Linguistics},
  pages = {30693--30718},
  doi = {10.18653/v1/2026.findings-acl.1533}
}

@inproceedings{liao2025kernelevolve,
  author = {Liao, Gang and Qin, Hongsen and Wang, Ying and Golden, Alicia and Kuchnik, Michael and Yetim, Yavuz and others},
  title = {{KernelEvolve: Scaling Agentic Kernel Coding for Heterogeneous AI Accelerators at Meta}},
  booktitle = {Proceedings of the 53rd Annual International Symposium on Computer Architecture (ISCA '26)},
  pages = {733--747},
  year = {2026},
  publisher = {IEEE},
  address = {Raleigh, NC, USA},
  eprint = {2512.23236},
  archivePrefix = {arXiv},
  primaryClass = {cs.LG},
  doi = {10.1109/ISCA66397.2026.00063}
}

@misc{novikov2025alphaevolve,
  author = {Novikov, Alexander and V{\~u}, Ng{\^a}n and Eisenberger, Marvin and Dupont, Emilien and Huang, Po-Sen and Wagner, Adam Zsolt and Shirobokov, Sergey and Kozlovskii, Borislav and Ruiz, Francisco J. R. and Mehrabian, Abbas and Kumar, M. Pawan and See, Abigail and Chaudhuri, Swarat and Holland, George and Davies, Alex and Nowozin, Sebastian and Kohli, Pushmeet and Balog, Matej},
  title = {{AlphaEvolve: A coding agent for scientific and algorithmic discovery}},
  year = {2025},
  eprint = {2506.13131},
  archivePrefix = {arXiv},
  primaryClass = {cs.AI},
  doi = {10.48550/arXiv.2506.13131}
}

@misc{ye2026cake,
  author = {Ye, Zihao and Huang, Yingyi and Jin, Hongyi and Hou, Bohan and Shao, Junru and Yu, Zhongming and Chen, Jinqi and Cowan, Meghan and Cao, Shiyi and Xing, Shanli and Chen, Hanfeng and Grover, Vinod and Chen, Tianqi and Ceze, Luis},
  title = {{CAKE: Compiler-Agent Co-Design for Frontier Kernel Evolution}},
  year = {2026},
  eprint = {2608.12629},
  archivePrefix = {arXiv},
  primaryClass = {cs.LG},
  doi = {10.48550/arXiv.2608.12629}
}

@misc{dong2026modelblaster,
  author = {Dong, Shengjun Kris and Nikiforov, Dima and Modi, Sahil and Damani, Sana and Lin, Edward C. and Hari, Siva Kumar Sastry and Kozyrakis, Christos},
  title = {{ModelBlaster: Closing the Performance Gap through Learning-Augmented Agents Across Models, Kernels and Hardware Backends}},
  year = {2026},
  eprint = {2611.04104},
  archivePrefix = {arXiv},
  primaryClass = {cs.LG},
  doi = {10.48550/arXiv.2611.04104}
}

@inproceedings{zhang2026accelopt,
  author = {Zhang, Genghan and Zhu, Shaowei and Wei, Anjiang and Song, Zhenyu and Nie, Allen and Jia, Zhen and Vijaykumar, Nandita and Wang, Yida and Olukotun, Kunle},
  title = {{AccelOpt: A Self-Improving LLM Agentic System for AI Accelerator Kernel Optimization}},
  booktitle = {Proceedings of Machine Learning and Systems (MLSys)},
  pages = {541--568},
  year = {2026},
  publisher = {MLSys},
  address = {Bellevue, WA, USA},
  eprint = {2511.15915},
  archivePrefix = {arXiv},
  primaryClass = {cs.LG},
  url = {https://proceedings.mlsys.org/paper_files/paper/2026/hash/0f8426558905746fc38da5e335700aec-Abstract-Conference.html},
  volume = {8}
}

@misc{jiang2026syclkittens,
  author = {Jiang, Yehong and Chen, Sheng and Fu, Fangwen and Chen, Yen-Kuang and Tian, Xinmin and Sul, Stuart H. and Arora, Simran},
  title = {{SyclKittens: A Tile Programming Model for Programmers and Coding Agents on Intel GPUs}},
  year = {2026},
  eprint = {2610.04277},
  archivePrefix = {arXiv},
  primaryClass = {cs.DC},
  doi = {10.48550/arXiv.2610.04277}
}

@misc{kalade2025npueval,
  author = {Kalade, Sarunas and Schelle, Graham},
  title = {{NPUEval: Optimizing NPU Kernels with LLMs and Open Source Compilers}},
  year = {2025},
  eprint = {2507.14403},
  archivePrefix = {arXiv},
  primaryClass = {cs.PL},
  doi = {10.48550/arXiv.2507.14403}
}

@misc{gloaguen2026agentsmd,
  author = {Gloaguen, Thibaud and M{\"u}ndler-Sasahara, Niels and M{\"u}ller, Mark Niklas and Raychev, Veselin and Vechev, Martin},
  title = {{Evaluating AGENTS.md: Are Repository-Level Context Files Helpful for Coding Agents?}},
  year = {2026},
  eprint = {2602.11988},
  archivePrefix = {arXiv},
  primaryClass = {cs.SE},
  doi = {10.48550/arXiv.2602.11988}
}

@inproceedings{chen2018tvm,
  author = {Chen, Tianqi and Moreau, Thierry and Jiang, Ziheng and Zheng, Lianmin and Yan, Eddie and Shen, Haichen and Cowan, Meghan and Wang, Leyuan and Hu, Yuwei and Ceze, Luis and Guestrin, Carlos and Krishnamurthy, Arvind},
  title = {{TVM: An Automated End-to-End Optimizing Compiler for Deep Learning}},
  booktitle = {13th USENIX Symposium on Operating Systems Design and Implementation (OSDI 18)},
  year = {2018},
  month = oct,
  isbn = {978-1-939133-08-3},
  address = {Carlsbad, CA, USA},
  pages = {578--594},
  publisher = {USENIX Association},
  url = {https://www.usenix.org/conference/osdi18/presentation/chen}
}

@inproceedings{zheng2020ansor,
  author = {Zheng, Lianmin and Jia, Chengfan and Sun, Minmin and Wu, Zhao and Yu, Cody Hao and Haj-Ali, Ameer and Wang, Yida and Yang, Jun and Zhuo, Danyang and Sen, Koushik and Gonzalez, Joseph E. and Stoica, Ion},
  title = {{Ansor: Generating High-Performance Tensor Programs for Deep Learning}},
  booktitle = {14th USENIX Symposium on Operating Systems Design and Implementation (OSDI 20)},
  year = {2020},
  month = nov,
  isbn = {978-1-939133-19-9},
  pages = {863--879},
  publisher = {USENIX Association},
  address = {Berkeley, CA, USA},
  url = {https://www.usenix.org/conference/osdi20/presentation/zheng}
}

@inproceedings{tillet2019triton,
  author = {Tillet, Philippe and Kung, H. T. and Cox, David},
  title = {{Triton: An Intermediate Language and Compiler for Tiled Neural Network Computations}},
  booktitle = {Proceedings of the 3rd ACM SIGPLAN International Workshop on Machine Learning and Programming Languages (MAPL '19)},
  pages = {10--19},
  year = {2019},
  publisher = {ACM},
  address = {New York, NY, USA},
  doi = {10.1145/3315508.3329973}
}

@inproceedings{wang2026tilelang,
  author = {Wang, Lei and Cheng, Yu and Shi, Yining and Mo, Zhiwen and Tang, Zhengju and Xie, Wenhao and Wu, Tong and Ma, Lingxiao and Xia, Yuqing and Xue, Jilong and Yang, Fan and Yang, Zhi},
  title = {{TileLang: Bridge Programmability and Performance in Modern Neural Kernels}},
  booktitle = {International Conference on Learning Representations (ICLR)},
  editor = {Vondrick, C. and Hariharan, B. and Raffel, C. and Pinto, L. and Yang, D. and Faust, A.},
  volume = {2026},
  year = {2026},
  publisher = {OpenReview.net},
  address = {Rio de Janeiro, Brazil},
  pages = {73099--73134},
  url = {https://proceedings.iclr.cc/paper_files/paper/2026/hash/76fb92288bf90360c527efb0d1c2aba6-Abstract-Conference.html}
}

@article{jain2026act,
  author = {Jain, Devansh and Pardeshi, Akash and Frigo, Marco and Khulbe, Kaustubh and Patel, Krut and Lochan, Saatvik and Arora, Jai and Mendis, Charith},
  title = {{Automatically Generating ML Compiler Backends from Tensor Accelerator ISA Descriptions}},
  journal = {Proceedings of the ACM on Programming Languages},
  volume = {10},
  number = {OOPSLA2},
  articleno = {325},
  pages = {288--319},
  numpages = {32},
  year = {2026},
  month = oct,
  publisher = {Association for Computing Machinery},
  address = {New York, NY, USA},
  doi = {10.1145/3839457}
}

@misc{an2026accelsync,
  author = {An, Hangcheng and Wang, Rui and Qian, Depei},
  title = {{AccelSync: Verifying Synchronization Coverage in Accelerator Pipeline Programs}},
  year = {2026},
  eprint = {2605.07881},
  archivePrefix = {arXiv},
  primaryClass = {cs.AR},
  doi = {10.48550/arXiv.2605.07881}
}

@inproceedings{sibidanov2022coremath,
  author = {Sibidanov, Alexei and Zimmermann, Paul and Glondu, St{\'e}phane},
  title = {{The CORE-MATH Project}},
  booktitle = {2022 IEEE 29th Symposium on Computer Arithmetic (ARITH)},
  pages = {26--34},
  year = {2022},
  publisher = {IEEE},
  doi = {10.1109/ARITH54963.2022.00014},
  address = {Piscataway, NJ, USA}
}

@inproceedings{spector2024thunderkittens,
  author = {Spector, Benjamin and Arora, Simran and Singhal, Aaryan and Parthasarathy, Arjun and Fu, Dan and R{\'e}, Christopher},
  title = {{ThunderKittens: Simple, Fast, and \textit{Adorable} Kernels}},
  booktitle = {International Conference on Learning Representations (ICLR)},
  editor = {Yue, Y. and Garg, A. and Peng, N. and Sha, F. and Yu, R.},
  volume = {2025},
  pages = {2097--2130},
  year = {2025},
  publisher = {OpenReview.net},
  address = {Singapore},
  url = {https://proceedings.iclr.cc/paper_files/paper/2025/hash/05dc08730e32441edff52b0fa6caab5f-Abstract-Conference.html}
}

@inproceedings{tortorella2022redmule,
  author = {Tortorella, Yvan and Bertaccini, Luca and Rossi, Davide and Benini, Luca and Conti, Francesco},
  title = {{RedMulE: A Compact FP16 Matrix-Multiplication Accelerator for Adaptive Deep Learning on RISC-V-Based Ultra-Low-Power SoCs}},
  booktitle = {2022 Design, Automation \& Test in Europe Conference \& Exhibition (DATE)},
  pages = {1099--1102},
  year = {2022},
  publisher = {IEEE},
  doi = {10.23919/DATE54114.2022.9774759},
  address = {Piscataway, NJ, USA}
}

@article{vasiljevic2021computesubstrate,
  author = {Vasiljevic, Jasmina and Bajic, Ljubisa and Capalija, Davor and Sokorac, Stanislav and Ignjatovic, Dragoljub and Bajic, Lejla and Trajkovic, Milos and Hamer, Ivan and Matosevic, Ivan and Cejkov, Aleksandar and Aydonat, Utku and Zhou, Tony and Gilani, Syed Zohaib and Paiva, Armond and Chu, Joseph and Maksimovic, Djordje and Chin, Stephen Alexander and Moudallal, Zahi and Rakhmati, Akhmed and Nijjar, Sean and Bhullar, Almeet and Drazic, Boris and Lee, Charles and Sun, James and Kwong, Kei-Ming and Connolly, James and Dooley, Miles and Farooq, Hassan and Chen, Joy Yu Ting and Walker, Matthew and Dabiri, Keivan and Mabee, Kyle and Lal, Rakesh Shaji and Rajatheva, Namal and Retnamma, Renjith and Karodi, Shripad and Rosen, Daniel and Munoz, Emilio and Lewycky, Andrew and Knezevic, Aleksandar and Kim, Raymond and Rui, Allan and Drouillard, Alexander and Thompson, David},
  title = {{Compute Substrate for Software 2.0}},
  journal = {IEEE Micro},
  volume = {41},
  number = {2},
  pages = {50--55},
  year = {2021},
  doi = {10.1109/MM.2021.3061912}
}

@misc{chen2021codex,
  author = {Chen, Mark and Tworek, Jerry and Jun, Heewoo and Yuan, Qiming and Ponde de Oliveira Pinto, Henrique and Kaplan, Jared and Edwards, Harri and Burda, Yuri and Joseph, Nicholas and Brockman, Greg and others},
  title = {{Evaluating Large Language Models Trained on Code}},
  year = {2021},
  eprint = {2107.03374},
  archivePrefix = {arXiv},
  primaryClass = {cs.LG},
  doi = {10.48550/arXiv.2107.03374}
}

@misc{zhang2026ptxbench,
  title = {{PTXBench: Benchmarking and Adapting LLMs for GPU Kernel Optimization with Architecture-specific PTX}},
  author = {Zhang, Genghan and Dong, Yixin and Fan, Chengze and Zeng, Zhichen and Yuan, Yueming and Zhu, Shaowei and Olukotun, Kunle},
  year = {2026},
  eprint = {2608.17379},
  archivePrefix = {arXiv},
  primaryClass = {cs.CL},
  doi = {10.48550/arXiv.2608.17379}
}

@misc{saba2026cutegen,
  title = {{CuTeGen: An LLM-Based Agentic Framework for Generation and Optimization of High-Performance GPU Kernels using CuTe}},
  author = {Saba, Tara and Chen, Zhiyang and Li, Jikai Jason and Ouyang, Anne and Si, Xujie and Long, Fan},
  year = {2026},
  eprint = {2604.01489},
  archivePrefix = {arXiv},
  primaryClass = {cs.LG},
  doi = {10.48550/arXiv.2604.01489}
}

@inproceedings{wen2025multikernelbench,
  author = {Wen, Zhongzhen and Zhang, Yinghui and Li, Zhong and Liu, Zhongxin and Xie, Linna and Zhang, Tian},
  title = {{MultiKernelBench: A Multi-platform Benchmark for Kernel Generation}},
  booktitle = {Proceedings of the 41st IEEE/ACM International Conference on Automated Software Engineering (ASE '26)},
  pages = {2076--2088},
  year = {2026},
  publisher = {ACM},
  address = {Munich, Germany},
  doi = {10.1145/3832783.3837460}
}

@misc{hong2025autocomp,
  author = {Hong, Charles and Bhatia, Sahil and Cheung, Alvin and Shao, Yakun Sophia},
  title = {{Autocomp: A Powerful and Portable Code Optimizer for Tensor Accelerators}},
  year = {2025},
  eprint = {2505.18574},
  archivePrefix = {arXiv},
  primaryClass = {cs.PL},
  doi = {10.48550/arXiv.2505.18574}
}

@misc{wen2026hawk,
  author = {Wen, Junyi and Zhuang, Ruiyan and Xu, Yongjia and Li, Pengtu and Zou, Rui and Chen, Hongyi and Wan, Chingman and Yang, Puxu and Chen, Wuhui and Wang, Yanlin},
  title = {{Hawk: Harnessing Hardware-Aware Knowledge for High-Performance NPU Kernel Generation}},
  year = {2026},
  eprint = {2607.01590},
  archivePrefix = {arXiv},
  doi = {10.48550/arXiv.2607.01590}
}

@misc{tang2026nkiagent,
  author = {Tang, Junjie and Huan, Jun and Zhou, Hao and Zhang, Yuhao and Wang, Lin},
  title = {{NKI-Agent: Domain-Specific Fine-Tuning and Agentic Tool Use for Neuron Kernel Generation}},
  year = {2026},
  eprint = {2607.04395},
  archivePrefix = {arXiv},
  note = {DL4C Workshop at ICML 2026},
  doi = {10.48550/arXiv.2607.04395}
}

@misc{yang2026tensorrace,
  author = {Yang, Ganxiang and Rong, Yi and Qiang, Wei and Gu, Ronghui},
  title = {{TensorRace: Verifying Data-Race Freedom of Modern GPU Kernels}},
  year = {2026},
  eprint = {2612.03145},
  archivePrefix = {arXiv},
  doi = {10.48550/arXiv.2612.03145}
}

@misc{wu2026sentryward,
  author = {Wu, Mengdi and Vennam, Sreeram and Mell, Stephen and Zhou, Ziwei and Kadam, Advay and Cheng, Xinhao and Costa, Francois and Aiken, Alex and Padon, Oded and Jia, Zhihao},
  title = {{SentryWard: Formal Verification of Warp-Specialized GPU Kernels}},
  year = {2026},
  eprint = {2611.33817},
  archivePrefix = {arXiv},
  doi = {10.48550/arXiv.2611.33817}
}

@inproceedings{jain2025taidl,
  author = {Jain, Devansh and Frigo, Marco and Arora, Jai and Pardeshi, Akash and Wang, Zhihao and Patel, Krut and Mendis, Charith},
  title = {{TAIDL}: Tensor Accelerator {ISA} Definition Language with Auto-generation of Scalable Test Oracles},
  booktitle = {Proceedings of the 58th IEEE/ACM International Symposium on Microarchitecture (MICRO '25)},
  year = {2025},
  publisher = {ACM},
  address = {New York, NY, USA},
  pages = {1316--1333},
  doi = {10.1145/3725843.3756075}
}

@article{zaruba2021snitch,
  author = {Zaruba, Florian and Schuiki, Fabian and Hoefler, Torsten and Benini, Luca},
  title = {Snitch: A Tiny Pseudo Dual-Issue Processor for Area and Energy Efficient Execution of Floating-Point Intensive Workloads},
  journal = {IEEE Transactions on Computers},
  volume = {70},
  number = {11},
  pages = {1845--1860},
  year = {2021},
  doi = {10.1109/TC.2020.3027900}
}

@inproceedings{cavalcante2022spatz,
  author = {Cavalcante, Matheus and W{\"u}thrich, Domenic and Perotti, Matteo and Riedel, Samuel and Benini, Luca},
  title = {Spatz: A Compact Vector Processing Unit for High-Performance and Energy-Efficient Shared-{L1} Clusters},
  booktitle = {Proceedings of the 41st IEEE/ACM International Conference on Computer-Aided Design (ICCAD '22)},
  pages = {1--9},
  publisher = {ACM},
  address = {New York, NY, USA},
  year = {2022},
  doi = {10.1145/3508352.3549367}
}

@article{benz2024idma,
  author = {Benz, Thomas and Rogenmoser, Michael and Scheffler, Paul and Riedel, Samuel and Ottaviano, Alessandro and Kurth, Andreas and Hoefler, Torsten and Benini, Luca},
  title = {A High-Performance, Energy-Efficient Modular {DMA} Engine Architecture},
  journal = {IEEE Transactions on Computers},
  volume = {73},
  number = {1},
  pages = {263--277},
  year = {2024},
  doi = {10.1109/TC.2023.3329930}
}

@inproceedings{zheng2026evokernel,
  author = {Zheng, Yujie and Li, Zhuo and Zhang, Shengtao and Wang, Jiaqian and Sheng, Junjie and Yan, Junchi and Zhang, Weinan and Wen, Ying and Tang, Bo and Wen, Muning},
  title = {{Towards Cold-Start Drafting and Continual Refining: A Value-Driven Memory Approach with Application to {NPU} Kernel Synthesis}},
  booktitle = {Proceedings of the 43rd International Conference on Machine Learning},
  editor = {Zhang, Tong and Dudik, Miroslav and Jaggi, Martin and Agarwal, Alekh and Li, Sharon and Schuurmans, Dale and Zhu, Jerry and Berkenkamp, Felix and Dong, Hanze and Bietti, Alberto},
  series = {Proceedings of Machine Learning Research},
  volume = {306},
  year = {2026},
  month = jul,
  publisher = {PMLR},
  address = {Seoul, South Korea},
  pages = {163313--163339},
  url = {https://proceedings.mlr.press/v306/zheng26h.html}
}

@misc{chun2026npuloop,
  author = {Chun, Byonggon},
  title = {{A Case Study of a Multi-Agent Kernel-Optimization Loop That Learns a New AI Accelerator}},
  year = {2026},
  eprint = {2610.38329},
  archivePrefix = {arXiv},
  primaryClass = {cs.LG},
  doi = {10.48550/arXiv.2610.38329}
}

@misc{tschand2026jaxbench,
  author = {Tschand, Arya and Hong, Charles and Walker, Julian and Cai, Nina and Wang, Shangkun and Subramanian, Suvinay and Dev, Sundar and Janapa Reddi, Vijay and Yazdanbakhsh, Amir and Sankaran, Sethu},
  title = {{JAXBench: Benchmarking Autonomous TPU Kernel Optimization}},
  year = {2026},
  eprint = {2607.20466},
  archivePrefix = {arXiv},
  primaryClass = {cs.LG},
  doi = {10.48550/arXiv.2607.20466}
}

@inproceedings{ragankelley2013halide,
  author = {Ragan-Kelley, Jonathan and Barnes, Connelly and Adams, Andrew and Paris, Sylvain and Durand, Fr{\'e}do and Amarasinghe, Saman},
  title = {{Halide: A Language and Compiler for Optimizing Parallelism, Locality, and Recomputation in Image Processing Pipelines}},
  booktitle = {Proceedings of the 34th ACM SIGPLAN Conference on Programming Language Design and Implementation (PLDI '13)},
  pages = {519--530},
  year = {2013},
  publisher = {ACM},
  address = {New York, NY, USA},
  doi = {10.1145/2491956.2462176}
}

@inproceedings{betts2012gpuverify,
  author = {Betts, Adam and Chong, Nathan and Donaldson, Alastair F. and Qadeer, Shaz and Thomson, Paul},
  title = {{GPUVerify: A Verifier for GPU Kernels}},
  booktitle = {Proceedings of the ACM International Conference on Object Oriented Programming Systems Languages and Applications (OOPSLA '12)},
  pages = {113--132},
  year = {2012},
  publisher = {ACM},
  address = {New York, NY, USA},
  doi = {10.1145/2384616.2384625}
}

@article{vanzee2015blis,
  author = {Van Zee, Field G. and van de Geijn, Robert A.},
  title = {{BLIS: A Framework for Rapidly Instantiating BLAS Functionality}},
  journal = {ACM Transactions on Mathematical Software},
  volume = {41},
  number = {3},
  articleno = {14},
  numpages = {33},
  year = {2015},
  publisher = {Association for Computing Machinery},
  doi = {10.1145/2764454},
}

@online{cutlass,
  author = {{NVIDIA}},
  title = {{CUTLASS: CUDA Templates for Linear Algebra Subroutines}},
  year = {2025},
  url = {https://github.com/NVIDIA/cutlass},
  urldate = {2026-12-05},
}

@inproceedings{ikarashi2022exo,
  author    = {Ikarashi, Yuka and Bernstein, Gilbert Louis and Reinking, Alex and Genc, Hasan and Ragan-Kelley, Jonathan},
  title     = {Exocompilation for Productive Programming of Hardware Accelerators},
  booktitle = {Proceedings of the 43rd ACM SIGPLAN International Conference on Programming Language Design and Implementation (PLDI)},
  pages     = {703--718},
  year      = {2022},
  publisher = {ACM},
  address   = {New York, NY, USA},
  doi       = {10.1145/3519939.3523446}
}

@inproceedings{lim2021rlibm32,
  author    = {Lim, Jay P. and Nagarakatte, Santosh},
  title     = {High Performance Correctly Rounded Math Libraries for 32-bit Floating Point Representations},
  booktitle = {Proceedings of the 42nd ACM SIGPLAN International Conference on Programming Language Design and Implementation (PLDI)},
  pages     = {359--374},
  year      = {2021},
  publisher = {ACM},
  address   = {New York, NY, USA},
  doi       = {10.1145/3453483.3454049}
}

@misc{zhou2023docprompting,
  author    = {Zhou, Shuyan and Alon, Uri and Xu, Frank F. and Wang, Zhiruo and Jiang, Zhengbao and Neubig, Graham},
  title     = {{DocPrompting}: Generating Code by Retrieving the Docs},
  howpublished = {International Conference on Learning Representations (ICLR)},
  year      = {2023},
  eprint    = {2207.05987},
  archivePrefix = {arXiv},
  primaryClass  = {cs.CL},
  doi       = {10.48550/arXiv.2207.05987}
}

@misc{chandran2026teal,
  author = {Chandran, Shriram and Calotoiu, Alexandru and Copik, Marcin and Hoefler, Torsten},
  title = {{Teal: Verifiable Kernel Compilation through Instruction-Centric Lifting}},
  year = {2026},
  eprint = {2611.41077},
  archivePrefix = {arXiv},
  primaryClass = {cs.PL},
  doi = {10.48550/arXiv.2611.41077}
}

@misc{chen2026ascendevolve,
  author = {Chen, Xi and Shen, Ming and Yan, Haotian and Sun, Ruoyu and Yao, Tianjun},
  title = {{Beyond Experience: Knowledge-Guided Evolution for NPU Kernel Generation}},
  year = {2026},
  eprint = {2610.27588},
  archivePrefix = {arXiv},
  primaryClass = {cs.AI},
  doi = {10.48550/arXiv.2610.27588}
}

@misc{fan2026sage,
  author = {Fan, Longxiao and Zhang, Tao and Yan, Han and Li, Jiajun and Song, Mingcong and Long, Guoping and Si, Hongjie and Sun, Weiwei},
  title = {{From Experience to Expertise: Adoption-Aware Memory Learning for Data-Scarce NPU Kernel Synthesis}},
  year = {2026},
  eprint = {2609.35568},
  archivePrefix = {arXiv},
  primaryClass = {cs.AR},
  doi = {10.48550/arXiv.2609.35568}
}

@inproceedings{gao2026tensorlift,
  author = {Gao, Ruijie and Jin, Haoran and Yang, Jirong and Bleier, Nathaniel},
  title = {{TensorLift: Automatic Extraction of Tensor-Level ISA Semantics from Accelerator RTL via MLIR Semantic Lifting}},
  booktitle = {Proceedings of the 45th IEEE/ACM International Conference on Computer-Aided Design (ICCAD '26)},
  year = {2026},
  publisher = {ACM},
  address = {New York, NY, USA},
  eprint = {2604.13523},
  archivePrefix = {arXiv}
}

@misc{laban2025multiturn,
  author = {Laban, Philippe and Hayashi, Hiroaki and Zhou, Yingbo and Neville, Jennifer},
  title = {{LLMs Get Lost In Multi-Turn Conversation}},
  year = {2025},
  eprint = {2505.06120},
  archivePrefix = {arXiv},
  primaryClass = {cs.CL},
  doi = {10.48550/arXiv.2505.06120}
}

@misc{arman2026compactdocs,
  author = {Arman, Md Shohel and Molybog, Igor},
  title = {{Compact Documentation for Coding Agents: A Benchmark, an Optimizer, and Why It Does Not Transfer}},
  year = {2026},
  eprint = {2609.31587},
  archivePrefix = {arXiv},
  primaryClass = {cs.SE},
  doi = {10.48550/arXiv.2609.31587}
}

@misc{zhang2026klineage,
  author = {Zhang, Shuoming and Yu, Qiuchu and Xu, Ruiyuan and Zhang, Chenjing and Peng, Junjie and Xie, Zhicheng and Zhang, Yangyu and Shi, Xiyu and Liu, Ying and Li, Guangli and Feng, Xiaobing and Cui, Huimin and Zhang, Xingjun and Zhao, Jiacheng},
  title = {{KLineage: Recovering the Missing When of Kernel Optimization by Deoptimizing Experts}},
  year = {2026},
  eprint = {2605.28213},
  archivePrefix = {arXiv},
  primaryClass = {cs.AI},
  doi = {10.48550/arXiv.2605.28213}
}

@misc{veit2026kernelcontracts,
  author = {Veit, Cooper},
  title = {{Kernel Contracts: A Specification Language for ML Kernel Correctness Across Heterogeneous Silicon}},
  year = {2026},
  eprint = {2604.22032},
  archivePrefix = {arXiv},
  primaryClass = {cs.SE},
  doi = {10.48550/arXiv.2604.22032}
}

@misc{xu2026maia,
  title = {{Maia 200: A Software Defined Dataflow System for Large-scale AI Acceleration}},
  author = {Sherry Xu and Marco Heddes and Jackson Peng and Tom Savell and Monica Tang and Prashant Ranjan and Jesse Benson and Ofer Dekel and Saurabh Dighe and Anupama Kurpad and Artour Levin and Matthew Mattina and George Petre and Cheng Tang and Yuan Yu and Li Zhang and Torsten Hoefler},
  year = {2026},
  eprint = {2608.24664},
  archivePrefix = {arXiv},
  primaryClass = {cs.AR},
  doi = {10.48550/arXiv.2608.24664}
}

@misc{horold2026performance,
  title   = {Performance Portability Explained:
             Insights from Accelerating {ICON} Microphysics},
  author  = {H{\"o}rold, Faveo and Mania, Georgiana
             and Adamidis, Panagiotis and Balasubramanian, Harshada
             and Behrens, J{\"o}rg and Budanaz, Yakup
             and Calotoiu, Alexandru and Farabullini, Nicoletta
             and Herten, Andreas and Hoefler, Torsten
             and Koenneker, Yannik and Magkanaris, Ioannis
             and M{\"u}ller, Philip and M{\"u}ller, Ralf
             and Paone, Edoardo and Sawyer, William
             and Stevens, Bjorn and Vogt, Hannes},
  year    = {2026},
  eprint  = {2611.14204},
  archivePrefix = {arXiv},
  primaryClass  = {cs.DC},
  doi     = {10.48550/arXiv.2611.14204}
}

@article{zangl2015icon,
  title   = {The {ICON} ({ICOsahedral Non-hydrostatic})
             modelling framework of {DWD} and {MPI-M}:
             Description of the non-hydrostatic
             dynamical core},
  author  = {Z{\"a}ngl, G{\"u}nther and Reinert, Daniel
             and R{\'i}podas, Pilar and Baldauf, Michael},
  journal = {Quarterly Journal of the Royal
             Meteorological Society},
  volume  = {141},
  number  = {687},
  pages   = {563--579},
  year    = {2015},
  doi     = {10.1002/qj.2378}
}
